%% file: arxiv_main.tex
\documentclass{article}

\input{config}

\input{math_commands}

\usepackage[bottom]{footmisc}
\usepackage{graphicx}
\usepackage{wrapfig}

\runningtitle{Not All Audio Counts}

\title{Not All Audio Counts: Diagnosing and Mitigating the Speech–Nonspeech Gap in Large Audio-Language Models}

\author{%
Ziqi Wang$^{1}$, Boyan Han$^{2}$, Yiwei Wang$^{2}$, Junsong Yuan$^{3}$, Yujun Cai$^{2}$\thanks{Corresponding author}\\[3pt]
\normalfont $^{1}$Rutgers University \quad $^{2}$Southeast University \quad $^{3}$University at Buffalo, SUNY\\
\vspace{1mm}
\normalfont\texttt{ziqi.wang0908@rutgers.edu}%
}

\begin{document}

\setcounter{footnote}{1} % Use dagger for the corresponding-author footnote.
\maketitle

\enlargethispage{2\baselineskip}

\begin{bigaiabstract}
\begin{center}
    \LARGE\bf Abstract
\end{center}
\vskip .1in

\input{1_abstract}

\end{bigaiabstract}
\vskip .15in

\input{2_intro}

\input{3_related}

\input{4_method}
\input{5_experiment}

\input{6_results}

\input{7_conclusion}

{
\small
\bibliographystyle{unsrtnat}
\bibliography{ref}
}

\end{document}

%% file: config.tex
\PassOptionsToPackage{numbers, compress}{natbib}
\PassOptionsToPackage{dvipsnames,svgnames,x11names,HTML}{xcolor}
\usepackage{tech2025}

\usepackage[utf8]{inputenc} % allow utf-8 input
\usepackage[T1]{fontenc}    % use 8-bit T1 fonts
\usepackage[colorlinks=true,citecolor=SkyBlue,urlcolor=SkyBlue,linkcolor=SkyBlue]{hyperref}       % hyperlinks
\usepackage{url}            % simple URL typesetting
\usepackage{booktabs}       % professional-quality tables
\usepackage{amsfonts}       % blackboard math symbols
\usepackage{nicefrac}       % compact symbols for 1/2, etc.
\usepackage[nopatch=footnote]{microtype}
\usepackage{graphicx}

\usepackage{setspace}
\usepackage[most]{tcolorbox}
\usepackage[colorinlistoftodos]{todonotes}
\usepackage{array}
\usepackage{booktabs}
\usepackage{tabularx}
\usepackage{placeins}
\usepackage{silence}
\usepackage{xcolor}
\usepackage{colortbl}
\usepackage{multirow,makecell}
\usepackage[capitalise,noabbrev]{cleveref}
\usepackage{epigraph}
\usepackage{pifont}
\usepackage{ragged2e}
\usepackage{arydshln}
\usepackage{tikz}
\usetikzlibrary{decorations.shapes}
\usepackage{amsfonts}
\usepackage{amssymb}
\usepackage{enumitem}
\usepackage[normalem]{ulem}
\usepackage{hypcap}
\usepackage{capt-of}
\usepackage{fontawesome}
\usepackage{bm}
\usepackage{atbegshi}
\usepackage{nameref}
\usepackage{colortbl}
\usepackage{subfigure}
\usepackage{xspace,mfirstuc,tabulary}
\usepackage{newunicodechar}
\usepackage{atbegshi}
\usepackage{mdframed}
\usepackage{algorithm}
\usepackage[noend]{algpseudocode}
\usepackage{soul}
\usepackage{bbm}
\usepackage{rotating}
\usepackage[outline]{contour}
\usepackage{ifthen}
\usepackage{framed}
\usepackage{amsmath}
\usepackage{mathtools}

\usepackage{subfigure}
\usepackage{wrapfig}
\usepackage{caption}
\usepackage{float}
\usepackage{tcolorbox}
\usepackage{xspace}
\usepackage{pifont}
\usepackage[misc,geometry,weather]{ifsym}

\DeclareCaptionLabelSeparator{pipe}{\ $\mid$ }

\definecolor{OliveGreen}{rgb}{0.0, 0.5, 0.0}
\definecolor{NavyBlue}{rgb}{0.0, 0.0, 0.5}
\definecolor{prompttitlebg}{HTML}{E6EEF9} % A light, neutral blue for the title background
\definecolor{promptframe}{HTML}{B0C4DE}   % A slightly darker shade for the frame
\definecolor{promptbg}{HTML}{F8F9FA}      % A very light off-white for the main background

\newtcolorbox{prompt}[1]{
    breakable,
    colback=promptbg,
    colframe=promptframe,
    boxrule=1pt,
    arc=2mm,
    title={\textsc{#1}}, % The title format, using the provided argument
    fontupper=\ttfamily\small,
    fontlower=\ttfamily\small,
    colbacktitle=prompttitlebg, % Background color for the title bar
    coltitle=black, % Color of the title text
    parbox=false,  % Allow natural paragraph formatting
    text width=\linewidth-8mm,  % Ensure proper text width accounting for padding
    top=2mm,    % Reduced top space as title bar provides its own padding
    bottom=4mm,
    left=4mm,
    right=4mm,
    boxsep=1mm,
    toptitle=1.5mm, % Padding above title text
    bottomtitle=1.5mm, % Padding below title text
    enhanced,
    shadow={.5mm}{-.5mm}{0mm}{black!15},
    before upper={\setlength{\parindent}{0pt}\setlength{\parskip}{6pt}}, % Remove paragraph indentation and add paragraph spacing
    middle=2mm, % Space between parts when box breaks across pages
    after skip=\baselineskip, % Space after the box
    before skip=\baselineskip % Space before the box
}

\makeatletter
\def\icmldate#1{\gdef\@icmldate{#1}}
\icmldate{\today}
\makeatother
\definecolor{bigaired}{RGB}{156, 0, 0}
\definecolor{uclablue}{RGB}{39, 116, 174}

\definecolor{darkred}{RGB}{200, 0, 0}
\definecolor{darkblue}{RGB}{0, 0, 200}
\definecolor{blue}{RGB}{0, 0, 250}

\definecolor{light}{RGB}{225, 250, 250}
\definecolor{lightgray}{RGB}{0.9, 0.9, 0.9}
\definecolor{lightred}{RGB}{250, 200, 200}
\definecolor{lightblue}{RGB}{210, 220, 250}

\definecolor{doderblue}{RGB}{30, 144, 255}
\definecolor{select}{RGB}{222, 235, 247}
\definecolor{unselect}{RGB}{247, 207, 206}

\definecolor{lightgrey}{RGB}{247, 247, 247}
\definecolor{myblue}{RGB}{39,116,174}

\hypersetup{citecolor=uclablue, linkcolor=uclablue, urlcolor=bigaired}

\newenvironment{bigaiabstract}{
  \begin{tcolorbox}[
    colback=lightgrey,
    colframe=white,
    boxrule=0pt,
    arc=10pt,
    left=16pt,
    right=16pt,
    top=12pt,
    bottom=12pt,
    width=\textwidth,
    enlarge left by=0mm,
    before skip=10pt,
    after skip=10pt
  ]
  \normalsize
}{
  \end{tcolorbox}
}

\makeatletter
\newcommand*{\hyperlinkcite}[1]{\hyper@link{cite}{cite.#1}}
\makeatother

%% file: math_commands.tex
\usepackage{amsmath,amsfonts,bm}

\def\eqref#1{equation~\ref{#1}}
\def\1{\bm{1}}

\DeclareMathAlphabet{\mathsfit}{\encodingdefault}{\sfdefault}{m}{sl}
\SetMathAlphabet{\mathsfit}{bold}{\encodingdefault}{\sfdefault}{bx}{n}

\makeatletter
\DeclareRobustCommand\onedot{\futurelet\@let@token\@onedot}
\def\@onedot{\ifx\@let@token.\else.\null\fi\xspace}

\makeatother

%% file: 1_abstract.tex
% Abstract
This paper investigates the uneven utilization of speech and nonspeech (sound and music) audio in large audio-language models (LALMs). Existing studies primarily evaluate audio understanding through task accuracy or examine audio--text reliance at an aggregate level, leaving audio-type-specific utilization mechanisms largely unexplored. However, high accuracy on nonspeech tasks may reflect reliance on textual priors rather than audio evidence, potentially overstating audio utilization. In this work, we investigate the speech--nonspeech utilization gap by tracing audio information from encoding to final predictions through representation probing and causal information-flow analysis in LALMs. We find that nonspeech information remains decodable after audio encoding but encounters distinct bottlenecks during language-model processing: insufficient audio-to-text integration for music and ineffective answer readout for sound. Based on these findings, we propose bottleneck-targeted adaptation (BTA), which jointly adapts early and late language-model layers using LoRA and diagnosis-guided training objectives to address the corresponding bottlenecks. Experiments across three LALMs show that BTA improves average in-distribution nonspeech accuracy and audio contribution on MMAU-Pro and MMAR by 7.0 and 3.9 percentage points, while also achieving out-of-distribution accuracy gains on AIR-Bench and largely preserving speech performance with only 43--55\% of the trainable parameters required by conventional LoRA. The code is available at:  \url{https://github.com/ziqiwang0908/Not-All-Audio-Counts}.

%% file: 2_intro.tex
\section{Introduction}\label{sec:intro}
In recent years, large audio-language models (LALMs) have demonstrated strong audio understanding and reasoning capabilities across speech, sound, and music \citep{tang2024salmonn,chu2024qwen2audio,kimiteam2025kimiaudio,goel2025audioflamingo3,yang2026mossaudio,sakshi2025mmau,ma2025mmar,kumar2026mmaupro}. Prior studies have shown that LALMs often rely on textual priors rather than fully utilizing audio evidence in question answering, as when a model predicts cows mooing from a question mentioning a cattle farm, despite the recording containing only birdsong \citep{foo2026glitters,wang2025audiotextdisagree,chen2025listen}. To understand and mitigate this issue, existing work has investigated behavioral biases \citep{foo2026glitters,wang2025audiotextdisagree}, internal mechanisms \citep{yang2025audiolens,chen2026causaltracing,zhang2026direct,cho2026who}, and interventions to enhance audio utilization \citep{wang2025mata,glazer2026audioheads,hsu2025aad,chen2026caad}. However, these studies primarily examine overall audio--text reliance or speech-specific mechanisms \citep{chen2025listen,koduru2026heard,peng2026separating,zhao2026emotionneurons}, leaving unclear whether the same LALM utilizes speech, sound, and music to different extents in multiple-choice audio question answering.

\begin{figure}[t]
    \centering
    \includegraphics[
        width=1\linewidth,
        trim={0pt 0pt 0pt 0pt},
        clip
    ]{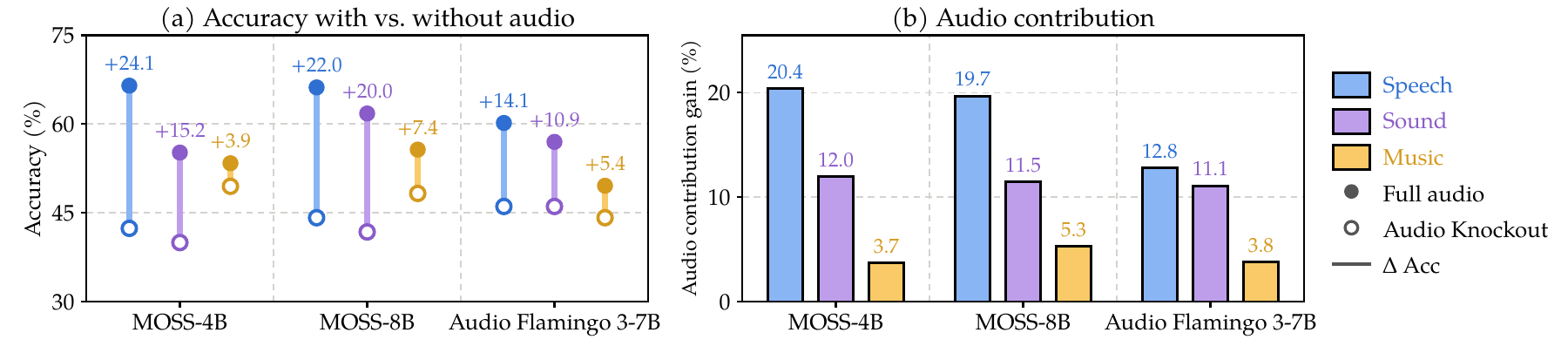}
    \vspace{-6mm}
    \caption{Preliminary study on MMAR across three LALMs. (a) Accuracy under full-input and audio knockout conditions, with lines indicating accuracy drops. (b) Audio contribution gain, measuring the change in correct-answer probability. Speech exhibits stronger audio dependence than nonspeech.}
    \label{fig:pre_study}
    \vspace{-1mm}
\end{figure}

To investigate this question, we evaluate three representative LALMs \citep{yang2026mossaudio,goel2025audioflamingo3} on MMAR \citep{ma2025mmar}, including questions about spoken content (speech), sound sources (sound), and musical characteristics (music). The results reveal higher accuracy on speech tasks than on nonspeech tasks involving sound and music (Figure~\ref{fig:pre_study}). However, accuracy alone cannot fully reflect audio utilization, as predictions may also rely on textual priors \citep{foo2026glitters,rouditchenko2025omnir1}. We therefore apply audio knockout \citep{geva2023dissecting,zhang2025crossmodalflow}, which blocks attention from all token positions to audio tokens across language-model layers while preserving the original input sequence, and compare predictions before and after the intervention. The results show larger accuracy drops and audio contribution gains on speech tasks, with speech accuracy dropping 92\% more and its audio contribution gain being 123\% higher than for nonspeech on average across the three LALMs, indicating LALMs’ greater reliance on audio evidence for speech than for nonspeech tasks. We term this disparity the speech--nonspeech gap. This raises a central question:

{\centering\textit{What causes the speech--nonspeech gap in audio utilization within the same LALM?}\par}

We hypothesize that the speech--nonspeech gap arises primarily during language-model processing in LALMs, rather than from limitations in audio encoding alone~\citep{sun2026sonicbench, jo2026wheresound, koduru2026heard}. Compared with speech, relevant nonspeech audio information may be insufficiently integrated into intermediate text representations or, even when available at the answer position, fail to effectively contribute to final predictions 
\citep{koduru2026heard,peng2026separating,zhang2026direct}. We therefore first examine whether audio encoding can explain the gap before investigating how encoded information is used within the language model.

Through our investigation, we find that audio encoding alone cannot fully explain the observed speech--nonspeech gap. By probing the audio encoder and modality adapter representations~\citep{alain2016probes,belinkov2022probing,sun2026sonicbench}, we find that relevant information from sound and music can be decoded from both encoder and adapter representations by using linear probes, despite their substantially smaller contributions to final predictions than speech. This discrepancy motivates further investigation into how encoded audio information is processed within the language model.

Information-flow analysis within the language model further reveals distinct bottlenecks underlying the speech--nonspeech gap. Along this information-processing pathway, audio primarily influences predictions through intermediate text representations, as evidenced by the limited effect of blocking direct attention from the answer position to audio tokens~\citep{geva2023dissecting,zhang2026direct,chen2026causaltracing}. This motivates a closer examination of audio-to-text integration, text-to-answer propagation, and answer readout across speech, sound, and music. For music, layer-wise activation patching~\citep{meng2022rome,zhang2024patching} reveals weaker and delayed recovery of audio-dependent effects from text representations compared with speech, pointing to an audio-to-text integration bottleneck. For sound, audio-dependent information has limited influence on final predictions despite relatively preserved audio-to-text integration, consistent with a readout bottleneck. Meanwhile, all three audio types exhibit comparable text-to-answer propagation patterns, making propagation an unlikely primary source of the gap. Targeted interventions provide additional support for these diagnoses: enhancing audio attention~\citep{wang2025mata,kang2025visualattentionsink} benefits music, whereas adjusting answer readout~\citep{turner2023actadd,rimsky2024caa} yields larger improvements for sound. These findings motivate adaptations tailored to the distinct bottlenecks.

Based on these findings, we propose bottleneck-targeted adaptation (BTA), which uses the identified bottlenecks to guide the selection of adaptation layers and training objectives. To address the integration bottleneck observed in music, BTA applies Low-Rank Adaptation (LoRA)~\citep{hu2021lora} to early-layer query and key projections to strengthen audio-to-text integration, guided by an integration loss that uses speech recovery patterns as a reference. To address the readout bottleneck observed in sound, BTA applies LoRA to late-layer attention output and MLP down-projections to improve answer readout, with a readout loss that encourages greater use of audio-dependent information in final predictions. Both sets of LoRA parameters are jointly optimized with audio-grounding and speech-preservation constraints to improve nonspeech audio utilization while maintaining speech performance. Experimental results show that BTA improves both accuracy and audio contribution on sound tasks, achieves smaller but consistent gains on music tasks, and largely preserves speech performance. Our main contributions are:
\begin{itemize}
    \item \textbf{Mechanistic Analysis.} Across three LALMs and multiple audio understanding benchmarks, we systematically trace audio information processing across speech, sound, and music. We find that the Speech--Nonspeech Gap cannot be explained by the audio encoder or modality adapter alone, but primarily arises during subsequent language-model processing.

    \item \textbf{Bottleneck Identification.} We identify two distinct bottlenecks underlying nonspeech audio underutilization: an integration bottleneck in music and a readout bottleneck in sound, revealing different failure mechanisms across audio types.

    \item \textbf{Bottleneck-Targeted Adaptation (BTA).} BTA uses targeted early- and late-layer LoRA to adapt fewer than 0.1\% of model parameters. Across three LALMs, it improves average in-distribution nonspeech accuracy and audio contribution by 7.0 and 3.9 percentage points, respectively, and out-of-distribution nonspeech accuracy by 2.0 points, while largely preserving speech performance.
\end{itemize}

%% file: 3_related.tex
\section{Related Work}\label{sec:related}
\paragraph{Audio Underutilization in LALMs.}
Audio benchmarks commonly evaluate LALM performance through task accuracy on understanding and reasoning tasks across speech, sound, and music \citep{yang2024airbench,sakshi2025mmau,ma2025mmar,kumar2026mmaupro,weck2024muchomusic,yin2026sseu,sun2026sonicbench}. Meanwhile, prior studies have found that LALMs often rely on textual priors \citep{pang2026voxparadox,kuan2025truehear}, retain some question-answering ability without audio evidence \citep{foo2026glitters,rouditchenko2025omnir1}, and favor text when it conflicts with audio information \citep{wang2025audiotextdisagree,chen2025listen}. These findings reveal audio underutilization in LALMs, but existing analyses mainly focus on the overall reliance on audio versus text, overlooking potential differences within the audio modality. Consequently, whether the same LALM utilizes speech, sound, and music to different extents remains insufficiently explored.

\paragraph{Mechanistic Analysis of Audio Processing.}
To understand why LALMs underutilize audio information, prior studies have examined internal audio processing in representations and information flow. Linear probing and representation decoding \citep{alain2016probes,yang2025audiolens} have shown that audio information can be recovered from internal representations without necessarily influencing final predictions \citep{koduru2026heard,peng2026separating}. Causal tracing and attention interventions further reveal how audio information influences predictions through intermediate text representations \citep{chen2026causaltracing,zhang2026direct,cho2026who,suharitdamrong2026senses}. More fine-grained analyses have identified specific attention heads and neurons involved in audio-related decisions \citep{glazer2026audioheads,zhao2026emotionneurons,huang2026iaan}. However, existing studies largely focus on specific components or processing stages, rather than systematically tracing audio information from encoding to final prediction to localize bottlenecks across audio types.

\paragraph{Interventions for Improving Audio Utilization.}
Existing efforts to improve audio utilization in LALMs span inference-time and training-time interventions. Inference-time approaches enhance attention to audio tokens \citep{wang2025mata,huang2026iaan}, steer specific attention heads \citep{glazer2026audioheads}, or employ contrastive decoding to strengthen audio evidence during prediction \citep{hsu2025aad,li2026temporalcontrastive}. Training-time methods improve audio grounding through contrastive distillation~\citep{chen2026caad}, counterfactual alignment~\citep{chen-etal-2026-aha,kuan2025listen,cosgrove2026mdpoaudio,baid2026acpo}, or parameter-efficient gating~\citep{ren-etal-2026-modality}. Although these methods improve audio utilization, they rarely account for distinct processing bottlenecks across audio types. How systematic, audio-type-specific mechanistic diagnoses can jointly guide the selection of adaptation locations and training objectives therefore remains underexplored.

%% file: 4_method.tex
\section{Method}\label{sec:method}
To investigate the speech--nonspeech gap, we combine mechanistic analysis in Section~\ref{sec:mech} with bottleneck-targeted adaptation in Section~\ref{sec:bta}. Specifically, we follow a localize--analyze--intervene workflow~\citep{meng2022rome,glazer2026audioheads,zhao2026emotionneurons}. We first compare audio utilization across speech, sound, and music from encoding to final prediction to locate the gap. We then analyze the distinct bottlenecks in sound and music and use these diagnoses to guide targeted training.

\begin{figure}[t]
    \centering
    \includegraphics[
        width=1\linewidth,
    ]{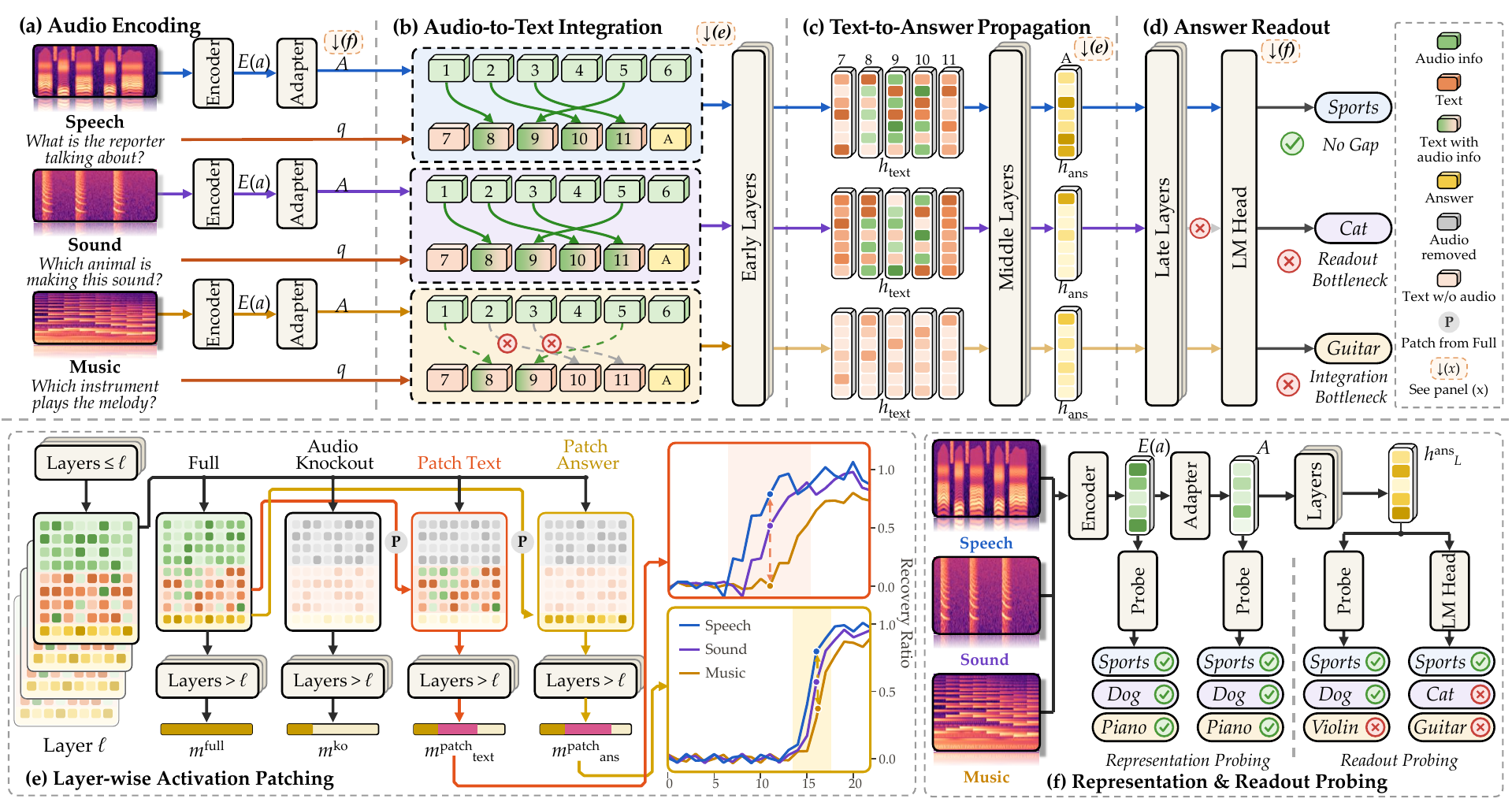}
    \caption{\textbf{Audio information flow and mechanistic analysis in LALMs.}
    \textbf{Top (a--d):} Speech, sound, and music are processed through four stages: audio encoding, audio-to-text integration, text-to-answer propagation, and answer readout. The illustration highlights distinct nonspeech bottlenecks: weaker and delayed integration for music and limited answer readout for sound.
    \textbf{Bottom (e--f):} Two complementary analyses investigate these processing stages. (e) Layer-wise activation patching traces audio-dependent effects through text and answer representations. (f) Representation probing assesses audio information decodability, while answer-position probing examines the distinction between decodable information and its contribution to final predictions.}
    \label{fig:method_analysis}
\end{figure}

\subsection{Preliminaries}\label{sec:prelim}
We consider multiple-choice audio question-answering tasks involving three audio types: speech, sound, and music. Each task consists of an audio input $a$, a question $q$, a set of candidate answers $\mathcal{C}=\{c_1,\ldots,c_K\}$, and a correct answer index $y\in\{1,\ldots,K\}$. 
A typical LALM \citep{gong2024ltu,tang2024salmonn,chu2024qwen2audio,goel2025audioflamingo3} processes these inputs using an audio encoder $E$, a modality adapter $P$, and a language model. The encoder extracts audio features from $a$, which are projected into audio token representations $A=P(E(a))$ by the adapter. The language model then processes these audio tokens alongside text tokens representing $q$ and $\mathcal{C}$ to predict the answer at position $i_{\mathrm{ans}}$. 
Based on this architecture, we divide audio information processing into four stages as illustrated in figure~\ref{fig:method_analysis}: audio encoding through the encoder and modality adapter, followed by audio-to-text integration, text-to-answer propagation, and answer readout within the language model. This decomposition allows us to distinguish whether audio information is insufficiently integrated into text representations, fails to propagate to the answer position, or has limited influence on final predictions despite reaching the answer position. We examine the first stage through representation probing in Section~\ref{sec:encoder} and the remaining stages through information-flow analysis in Section~\ref{sec:flow}.

\subsection{Mechanistic Analysis}\label{sec:mech}
To locate where the speech--nonspeech gap emerges and analyze its underlying bottlenecks, we first quantify the contribution of audio information to final predictions. Following our preliminary study (Fig.~\ref{fig:pre_study}), we use audio knockout ~\citep{geva2023dissecting,zhang2025crossmodalflow} to isolate the influence of audio information on model decisions. 
We quantify this influence using two complementary metrics. Accuracy drop measures the difference in answer accuracy between full-input and audio knockout conditions~\citep{foo2026glitters,rouditchenko2025omnir1}. Audio contribution gain (ACG) measures the corresponding difference in correct-answer probability and is defined as $\mathrm{ACG}=\mathbb{E}[p_y^{\mathrm{full}}-p_y^{\mathrm{knockout}}]$, where the two probabilities correspond to the full-input and audio knockout conditions, respectively. We next examine where the speech--nonspeech gap arises along the audio processing pathway, beginning with audio encoding.

\subsubsection{Encoder–Adapter Representation Probing}\label{sec:encoder}
We first examine whether the speech--nonspeech gap arises from information loss in the audio encoder or modality adapter. Using speech as a reference, we apply linear probes~\citep{alain2016probes,belinkov2022probing} to the encoder outputs $E(a)$ and adapter outputs $A=P(E(a))$ to assess information decodability across speech, sound, and music. 
The probes predict audio-related semantic labels across seven AIR-Bench classification tasks from fixed-dimensional representations, with the LALM frozen and random features serving as a baseline. We then compare probe performance with ACG across audio types to assess whether differences in encoded information can explain the observed gap in audio utilization.

\subsubsection{Language Model Information Flow Analysis}\label{sec:flow}
Having examined audio encoding, we further analyze how audio information is integrated, propagated, and used for answer readout within the language model. We first distinguish whether audio information directly influences the answer position or acts indirectly through intermediate text representations~\citep{vig2020causal,zhang2026direct,chen2026causaltracing}. To this end, we block attention from the answer position $i_{\mathrm{ans}}$ to audio tokens~\citep{geva2023dissecting,zhang2025crossmodalflow} while preserving other audio-to-text interactions. To quantify the contribution of direct audio access, we use the correct-answer logit margin~\citep{zhang2024patching} $m^u=z_y^u-\max_{k\ne y}z_k^u$, where $z_k^u$ denotes the output logit for candidate $c_k$ under condition $u$. We report the logit-margin difference between the full-input condition and the answer-position intervention. A small difference suggests a limited direct-path effect, motivating further analysis of audio integration, propagation, and readout.

\paragraph{Audio-to-Text Integration.}
To examine whether the speech--nonspeech gap emerges during audio-to-text integration, we apply layer-wise activation patching~\citep{meng2022rome,zhang2024patching,heimersheim2024patching}.
At layer $\ell$, we replace the hidden states under audio knockout at positions $S_{\mathrm{integration}}$, covering all prompt positions except audio tokens and the answer position, with their full-input counterparts and continue the  forward computation. The recovery ratio quantifies the proportion of the audio effect on final predictions recovered through this intervention:
\begin{equation}
    r_{\ell}^{(S_{\mathrm{integration}})} =
    \frac{m_{\ell,S_{\mathrm{integration}}}^{\mathrm{patch}}-m^{\mathrm{knockout}}}
    {m^{\mathrm{full}}-m^{\mathrm{knockout}}}
\end{equation}
where $m_{\ell,S_{\mathrm{integration}}}^{\mathrm{patch}}$ denotes the resulting logit margin. We compute median recovery ratios at each layer over samples with non-negligible audio effects to trace audio integration. If sound or music exhibits weaker or delayed text-side recovery than speech despite decodable encoder--adapter representations, this would suggest an integration bottleneck. To investigate the mechanisms underlying these differences in text-side recovery, we examine how text positions attend to audio tokens \citep{chen2026causaltracing,kulkarni26_interspeech}. Specifically, audio attention is quantified by using the average attention weights from text positions to audio tokens~\citep{wang2025mata,liu2024payingmoreattention}. We further use attention interventions~\citep{wang2025mata,liu2024payingmoreattention,kang2025visualattentionsink} to test whether insufficient audio attention contributes to the integration bottleneck.

\paragraph{Text-to-Answer Propagation.}
Having analyzed audio-to-text integration, we next investigate whether audio information propagates from text representations to the answer position. We apply the same activation-patching procedure to the answer position $S_{\mathrm{propagation}}$ to obtain the corresponding recovery curve $r_{\ell}^{(S_{\mathrm{propagation}})}$. Similar propagation recovery curves across the three audio types would suggest comparable propagation patterns, indicating that propagation may not be the primary source of the speech--nonspeech gap and motivating further analysis of answer readout.

\paragraph{Answer Readout.}
Beyond information propagation, we examine whether audio information at the answer position is effectively used for final predictions. 
We train probes~\citep{alain2016probes,hewitt2019control} on answer-position hidden states to assess whether answer-relevant audio information is decodable at the answer position. Since decodability alone does not establish that the model uses this information for prediction~\citep{belinkov2022probing,ravichander2021probing,elazar2021amnesic}, we further intervene on the readout direction at the answer position~\citep{li2023iti,turner2023actadd,rimsky2024caa} and compare logit margins and audio contributions before and after the intervention. If audio-dependent effects are recoverable at the answer position but have limited influence on the original prediction, while readout intervention increases their contribution to the correct answer, this suggests a readout bottleneck.

Together, these analyses distinguish the integration bottleneck in music from the readout bottleneck in sound, providing the basis for BTA in Section~\ref{sec:bta}.

\subsection{Bottleneck-Targeted Adaptation}\label{sec:bta}

\begin{figure}[t]
    \centering
    \includegraphics[
        width=1\linewidth
    ]{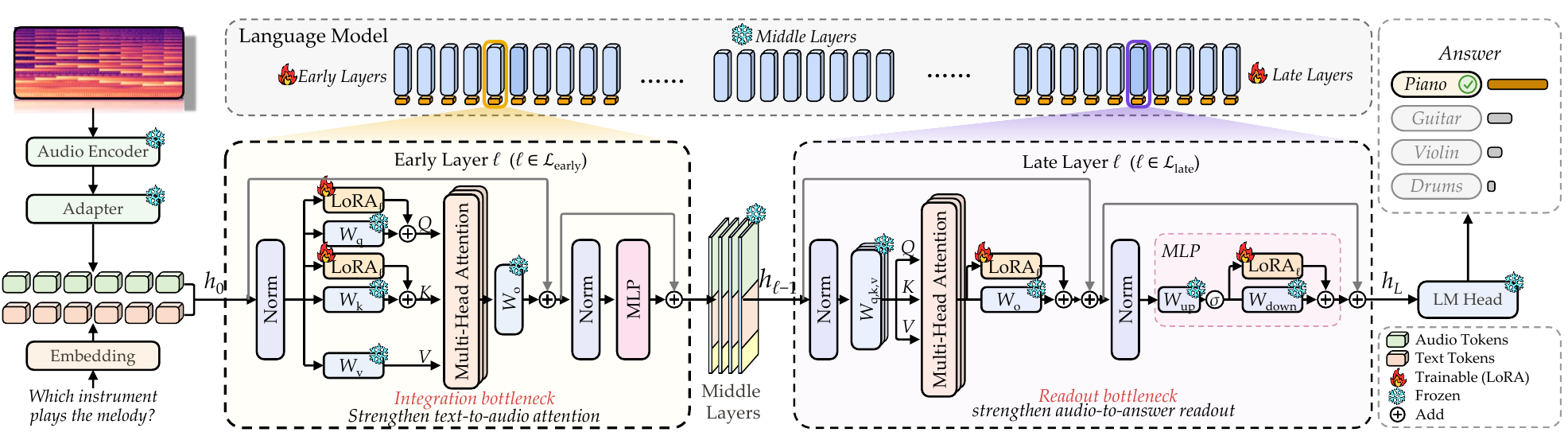}
    \caption{\textbf{Bottleneck-Targeted Adaptation (BTA) in LALMs.}
    All pretrained parameters remain frozen, while LoRA modules are introduced at selected language model layers. In early layers, LoRA is applied to query and key projections ($W_q$, $W_k$) to strengthen audio-to-text integration. In late layers, LoRA targets attention output and MLP down-projections ($W_o$, $W_{\mathrm{down}}$) to improve answer readout. Both sets of LoRA parameters are jointly optimized to address the corresponding bottlenecks.}
    \label{fig:method_bta}
\end{figure}

The integration and readout bottlenecks identified in Section~\ref{sec:mech} motivate targeted adaptation at different stages of the language model. We therefore propose bottleneck-targeted adaptation (BTA) to improve nonspeech audio utilization and reduce the speech--nonspeech gap while preserving speech performance. As illustrated in Figure~\ref{fig:method_bta}, BTA adapts early and late language-model layers to target integration and readout, respectively (Section~\ref{sec:bta-param}). These adaptations are jointly optimized using diagnosis-guided training objectives derived from information-flow analysis (Section~\ref{sec:bta-obj}).

\subsubsection{Targeted Parameter Adaptation}\label{sec:bta-param}
We implement this bottleneck-specific adaptation by applying Low-Rank Adaptation (LoRA)~\citep{hu2021lora} to selected language model projections, while keeping the audio encoder, modality adapter, and pretrained language model weights frozen. For integration, we target early-layer query and key projections to adjust how text positions attend to audio tokens. For readout, we target late-layer attention output and MLP down-projections to improve how available audio information contributes to answer representations~\citep{geva2021ffn,geva2022ffn,geva2023dissecting}. Specifically, adapted projections at layer $\ell$ are:
\begin{equation}
    \mathcal{W}_{\ell}^{\mathrm{LoRA}} =
    \begin{cases}
        \{W_q,W_k\}, & \ell \in \mathcal{L}_{\mathrm{early}},\\
        \{W_o,W_{\mathrm{down}}\}, & \ell \in \mathcal{L}_{\mathrm{late}},\\
        \varnothing, & \text{otherwise}.
    \end{cases}
\end{equation}
where $\mathcal{L}_{\mathrm{early}}$ and $\mathcal{L}_{\mathrm{late}}$ denote the selected early and late layers, respectively. Guided by the recovery patterns identified in Section~\ref{sec:flow}, we select the first quarter of layers for audio-to-text integration and the last third for answer readout, covering the stages where audio information is integrated into text representations and subsequently recovered at the answer position. Both sets of LoRA parameters are jointly optimized using the diagnosis-guided objectives described in Section~\ref{sec:bta-obj}.

\subsubsection{Diagnosis-Guided Training Objectives}\label{sec:bta-obj}
With the adaptation locations specified, we use the corresponding information-flow diagnostics to guide the joint optimization of these LoRA modules, alongside standard answer supervision.

\paragraph{Integration Objective.}
The integration objective uses the median speech recovery curve from Section~\ref{sec:flow} as a reference to define layer-wise recovery targets $\rho_\ell$ for nonspeech audio. We then penalize early layers where the recovery ratio falls below the target:
\begin{equation}
    \mathcal{L}_{\mathrm{int}} =
    \sum_{\ell \in \mathcal{L}_{\mathrm{early}}}
    \left[
        \max\left(0, \rho_\ell -
        r_\ell^{(S_{\mathrm{integration}})}\right)
    \right]^2.
\end{equation}
During training, the recovery ratio $r_\ell^{(S_{\mathrm{integration}})}$
is computed using the adapted model, while the speech-derived
reference targets $\rho_\ell$ remain fixed.
This objective encourages stronger integration of audio information
into text representations by improving the recovery of
audio-dependent prediction effects.

\paragraph{Readout Objective.}
Readout supervision targets a different stage, strengthening audio-dependent evidence already reflected in the model's predictions. Specifically, we construct a target distribution by amplifying the logit differences between full-input and audio knockout conditions using the frozen base model~\citep{li2023contrastive,leng2024vcd,hsu2025aad}:
\begin{equation}
    \tilde{\mathbf{p}} =
    \operatorname{softmax}\left(
        \mathbf{z}_{\mathrm{base}}^{\mathrm{full}}
        + \beta \left(
            \mathbf{z}_{\mathrm{base}}^{\mathrm{full}}
            - \mathbf{z}_{\mathrm{base}}^{\mathrm{knockout}}
        \right)
    \right),
\end{equation}
where $\mathbf{z}_{\mathrm{base}}^u$ denotes the frozen base model's logit vector under condition $u$, $\beta$ controls the strength of the audio contrast, and $\tilde{\mathbf{p}}$ denotes the resulting target distribution. We distill this target distribution into the adapted model~\citep{chen2026caad} only when it increases the probability of the correct answer:
\begin{equation}
    \mathcal{L}_{\mathrm{read}} =
    \mathbb{1}\left[
        \tilde{p}_y > p_{\mathrm{base},y}^{\mathrm{full}}
    \right]
    D_{\mathrm{KL}}\left(
        \tilde{\mathbf{p}}
        \,\|\, \mathbf{p}_{\theta}^{\mathrm{full}}
    \right),
\end{equation}
where $\mathbf{p}_{\theta}^{\mathrm{full}}$ denotes the adapted model's prediction distribution. This objective encourages more effective use of existing audio evidence to support correct predictions.

\definecolor{bandA}{HTML}{E6E3F5}
\definecolor{bandB}{HTML}{FBE8D5}
\definecolor{bandC}{HTML}{DDEFEA}
\newcolumntype{Y}{>{\centering\arraybackslash}X}

\begin{table*}[t]
\centering
\caption{\textbf{Accuracy (\%) of BTA and baselines across three LALMs.}
Results are reported on MMAU-Pro and MMAR held-out test sets (ID) and AIR-Bench (OOD), covering speech, sound, and music. For trainable methods, ID results use models adapted separately on each benchmark, while OOD results use MMAU-Pro-adapted models. \#Params denotes the number of trainable parameters, and Avg denotes the unweighted mean accuracy across all nine benchmark--audio-type settings. The best results for each model are shown in bold.}

\label{tab:main}
\fontsize{8pt}{7.5pt}\selectfont
\setlength{\tabcolsep}{3pt}
\renewcommand{\arraystretch}{1.15}
\begin{tabularx}{1\textwidth}{lc|YYY|YYY|YYY|Y}
\toprule
\multirow{2}{*}{\textbf{Method}} & \multirow{2}{*}{\textbf{\#Params}} & \multicolumn{3}{c|}{\textbf{MMAU-Pro (ID)}} & \multicolumn{3}{c|}{\textbf{MMAR (ID)}} & \multicolumn{3}{c|}{\textbf{AIR-Bench (OOD)}} & \multirow{2}{*}{\textbf{Avg}} \\
\cmidrule(lr){3-5}\cmidrule(lr){6-8}\cmidrule(lr){9-11}
 & & Speech & Sound & Music & Speech & Sound & Music & Speech & Sound & Music & \\
\specialrule{\lightrulewidth}{\belowrulesep}{0pt}
\rowcolor{bandA} \multicolumn{12}{c}{\rule[-0.9ex]{0pt}{3ex}\textit{Model: MOSS-Audio-4B-Instruct}} \\
\specialrule{\lightrulewidth}{0pt}{\belowrulesep}
Base model & -- & 57.5 & 50.5 & 68.0 & 72.9 & 48.5 & 41.5 & 62.2 & 65.2 & 46.8 & 57.0 \\
\midrule
MATA~\citep{wang2025mata} & 0 & 58.1 & 50.5 & 67.6 & 72.9 & 45.5 & 41.5 & 62.2 & 64.4 & 47.2 & 56.7 \\
AAD~\citep{hsu2025aad} & 0 & 60.9 & 50.5 & 68.7 & 66.1 & 54.5 & 46.3 & 63.4 & \textbf{68.2} & 49.0 & 58.6 \\
\midrule
LoRA~\citep{hu2021lora} & 5.90M & \textbf{63.7} & \textbf{66.0} & \textbf{72.9} & 72.9 & 57.6 & 43.9 & 65.4 & 67.8 & 53.2 & 62.6 \\
MSG~\citep{ren-etal-2026-modality} & 5.90M & \textbf{63.7} & 65.5 & 72.5 & 71.2 & \textbf{60.6} & \textbf{48.8} & \textbf{66.6} & \textbf{68.2} & \textbf{53.6} & \textbf{63.4} \\
\textbf{BTA (Ours)} & \textbf{2.56M} & 56.4 & 65.0 & 69.4 & \textbf{74.6} & 54.5 & 43.9 & 62.4 & 67.6 & 48.4 & 60.2 \\
\specialrule{\lightrulewidth}{\belowrulesep}{0pt}
\rowcolor{bandB} \multicolumn{12}{c}{\rule[-0.9ex]{0pt}{3ex}\textit{Model: MOSS-Audio-8B-Instruct}} \\
\specialrule{\lightrulewidth}{0pt}{\belowrulesep}
Base model & -- & 65.4 & 46.6 & 70.4 & 74.6 & 57.6 & 46.3 & 64.2 & 70.2 & 44.0 & 59.9 \\
\midrule
MATA~\citep{wang2025mata} & 0 & 64.8 & 46.6 & 70.1 & 76.3 & 57.6 & 46.3 & 64.4 & 70.8 & 43.4 & 60.0 \\
AAD~\citep{hsu2025aad} & 0 & 65.9 & 50.0 & 72.2 & 72.9 & 48.5 & 43.9 & 66.6 & \textbf{73.4} & 48.8 & 60.2 \\
\midrule
LoRA~\citep{hu2021lora} & 7.67M & \textbf{71.5} & \textbf{70.9} & 70.8 & \textbf{83.1} & 57.6 & 43.9 & \textbf{68.6} & 72.8 & 51.4 & \textbf{65.6} \\
MSG~\citep{ren-etal-2026-modality} & 7.67M & 70.9 & \textbf{70.9} & \textbf{75.4} & 81.4 & 51.5 & 43.9 & 68.4 & 72.8 & \textbf{52.0} & 65.2 \\
\textbf{BTA (Ours)} & \textbf{3.32M} & 64.2 & 68.0 & 72.2 & 74.6 & \textbf{69.7} & \textbf{51.2} & 63.6 & 71.4 & 47.2 & 64.7 \\
\specialrule{\lightrulewidth}{\belowrulesep}{0pt}
\rowcolor{bandC} \multicolumn{12}{c}{\rule[-0.9ex]{0pt}{3ex}\textit{Model: Audio Flamingo 3}} \\
\specialrule{\lightrulewidth}{0pt}{\belowrulesep}
Base model & -- & 60.9 & 53.9 & 70.1 & 62.7 & 54.5 & 48.8 & 63.6 & 75.2 & 61.0 & 61.2 \\
\midrule
MATA~\citep{wang2025mata} & 0 & 61.5 & 53.4 & 69.7 & 59.3 & 54.5 & 48.8 & 64.8 & 75.4 & 61.4 & 61.0 \\
AAD~\citep{hsu2025aad} & 0 & 60.3 & 51.9 & 68.7 & 54.2 & 48.5 & \textbf{51.2} & 64.4 & 77.8 & \textbf{64.0} & 60.1 \\
\midrule
LoRA~\citep{hu2021lora} & 5.05M & \textbf{62.6} & 68.9 & 70.8 & 67.8 & 54.5 & 39.0 & 66.0 & 78.6 & 61.6 & 63.3 \\
MSG~\citep{ren-etal-2026-modality} & 5.05M & 60.9 & \textbf{71.4} & \textbf{73.9} & \textbf{71.2} & \textbf{57.6} & 43.9 & \textbf{66.4} & \textbf{79.6} & 63.6 & \textbf{65.4} \\
\textbf{BTA (Ours)} & \textbf{2.77M} & 60.9 & 70.4 & 71.1 & 61.0 & 54.5 & \textbf{51.2} & 63.4 & 77.8 & 62.2 & 63.6 \\
\bottomrule
\end{tabularx}
\end{table*}

\paragraph{Audio Grounding and Speech Preservation.}
To narrow the speech--nonspeech gap while preserving speech performance, we complement the integration and readout objectives with audio-grounding and preservation constraints. The grounding loss encourages a larger correct-answer logit margin under the full-input condition than under audio knockout, while the prior preservation loss keeps the adapted model's knockout predictions close to those of the frozen base model, limiting artificial increases in audio-dependent margins through degraded audio-free predictions~\citep{li2018lwf}:
\begin{equation}
\begin{gathered}
    \mathcal{L}_{\mathrm{ground}}
    = \operatorname{softplus}\left(
        \tau -
        (m_{\theta}^{\mathrm{full}} -
        m_{\theta}^{\mathrm{knockout}})
    \right), \\
    \mathcal{L}_{\mathrm{prior}}
    = D_{\mathrm{KL}}\left(
        \mathbf{p}_{\mathrm{base}}^{\mathrm{knockout}}
        \,\|\, \mathbf{p}_{\theta}^{\mathrm{knockout}}
    \right),
\end{gathered}
\end{equation}
where $\tau$ specifies the target audio-dependent margin gain,
and $\theta$ denotes the adapted model. Alongside these nonspeech constraints, we preserve speech
performance through answer supervision and distillation
from the frozen base model under both full-input and
audio knockout conditions~\citep{hinton2015distilling,li2018lwf}:
\begin{equation}
    \mathcal{L}_{\mathrm{pres}}
    = D_{\mathrm{KL}}\left(
        \mathbf{p}_{\mathrm{base}}^{\mathrm{full}}
        \,\|\, \mathbf{p}_{\theta}^{\mathrm{full}}
    \right)
    + D_{\mathrm{KL}}\left(
        \mathbf{p}_{\mathrm{base}}^{\mathrm{knockout}}
        \,\|\, \mathbf{p}_{\theta}^{\mathrm{knockout}}
    \right).
\end{equation}

Finally, we define separate training objectives for nonspeech and speech samples:
\begin{equation}
\begin{gathered}
    \mathcal{L}_{\mathrm{NS}}
    =
    \mathcal{L}_{\mathrm{CE}}
    + \lambda_{\mathrm{int}}\mathcal{L}_{\mathrm{int}}
    + \lambda_{\mathrm{read}}\mathcal{L}_{\mathrm{read}}
    + \lambda_{\mathrm{ground}}\mathcal{L}_{\mathrm{ground}}
    + \lambda_{\mathrm{prior}}\mathcal{L}_{\mathrm{prior}}, \\
    \mathcal{L}_{\mathrm{S}}
    =
    \alpha\mathcal{L}_{\mathrm{CE}}
    + \lambda_{\mathrm{pres}}\mathcal{L}_{\mathrm{pres}}.
\end{gathered}
\end{equation}
Here, $\mathcal{L}_{\mathrm{CE}}=-\log p_{\theta,y}^{\mathrm{full}}$ denotes standard answer supervision, while $\lambda$ and $\alpha$ denote the corresponding loss weights. During training, we apply $\mathcal{L}_{\mathrm{S}}$ to speech samples and $\mathcal{L}_{\mathrm{NS}}$ to sound and music samples, jointly optimizing the same LoRA parameters to improve nonspeech audio utilization while preserving speech performance.

%% file: 5_experiment.tex
\section{Experiment Setup}\label{sec:exp}

\subsection{Models and Datasets}\label{sec:exp-data}

\paragraph{Models.}
We evaluate three open-source LALMs with different parameter scales and architectures: MOSS-Audio-4B-Instruct, MOSS-Audio-8B-Instruct \citep{yang2026mossaudio}, and Audio Flamingo 3 \citep{goel2025audioflamingo3}. All three models support speech, sound, and music understanding, allowing us to examine the speech--nonspeech gap across different model configurations.

\paragraph{Datasets.}
We use multiple-choice audio question-answering tasks from MMAR \citep{ma2025mmar} and MMAU-Pro \citep{kumar2026mmaupro}, covering speech, sound, and music. For BTA training, each benchmark is independently divided into training, validation, and test sets using a stratified 60\%/20\%/20\% split across audio types. To assess cross-benchmark generalization, we additionally construct an external evaluation set from AIR-Bench \citep{yang2024airbench}. We sample 500 questions each from speech, sound, and music in its foundational audio understanding tasks, balancing task types within each category to obtain 1,500 fixed evaluation examples. Models adapted on MMAU-Pro are evaluated on this external set and compared with their original models on the same examples.

\paragraph{Baselines.}
We compare BTA with representative inference-time interventions and parameter-efficient adaptation methods. The training-free baselines include MATA~\citep{wang2025mata}, which enhances attention to audio tokens, and AAD~\citep{hsu2025aad}, which applies audio-aware contrastive decoding. The trainable baselines include standard LoRA~\citep{hu2021lora} as a general adaptation baseline and modality-specific gating (MSG)~\citep{ren-etal-2026-modality} as a modality-aware alternative. Both trainable baselines use the same training data splits as BTA.

\begin{figure}[t]
    \centering
    \includegraphics[
        width=0.9\linewidth,
        trim={0pt 0pt 0pt 0pt},
        clip
    ]{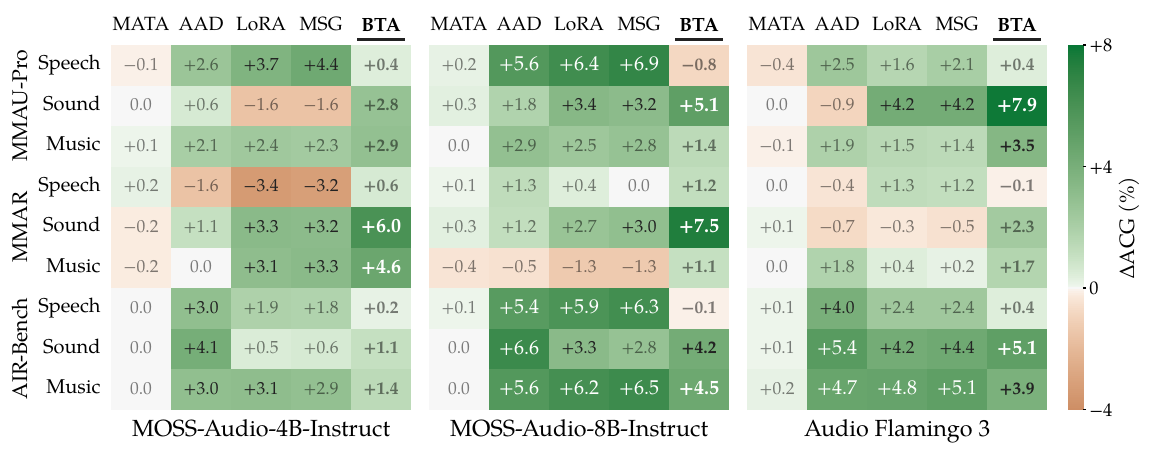} % acg_heatmap_1
    \vspace{-2mm}
    \caption{\textbf{Changes in audio contribution gain (ACG) relative to the base model.}
    Each cell reports $\Delta\mathrm{ACG}=\mathrm{ACG}_{\mathrm{method}}-\mathrm{ACG}_{\mathrm{base}}$ across three LALMs on MMAU-Pro and MMAR (ID) and AIR-Bench (OOD). Green indicates increased audio contribution, while orange indicates decreased contribution.}
    \label{fig:acg}
\end{figure}

\begin{figure}[t]
    \centering
    \includegraphics[
        width=0.95\linewidth,
        trim={0pt 0pt 0pt 0pt},
        clip
    ]{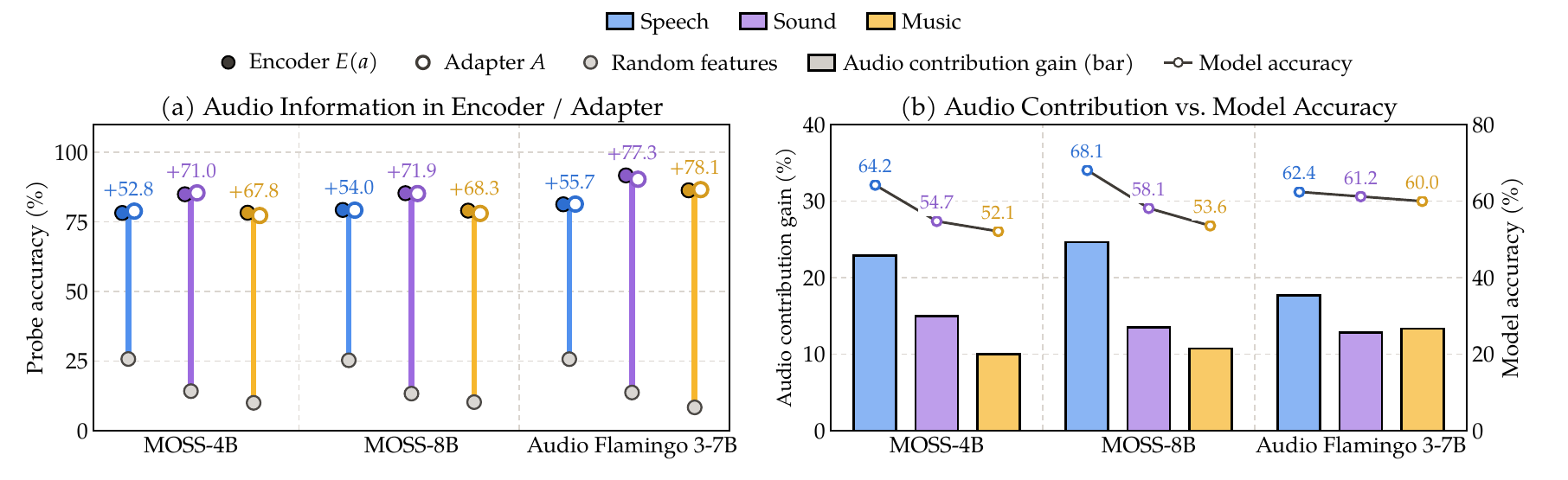}
    \vspace{-3mm}
    \caption{\textbf{Audio information decodability and utilization across three LALMs.}
    (a) Linear probes on encoder and adapter representations across seven AIR-Bench classification tasks versus random features. Labels show mean probing performance and gains over random features.
    (b) ACG and question-answering accuracy for speech, sound, and music, averaged equally over MMAU-Pro, MMAR, and AIR-Bench.}
    \label{fig:probing}
\end{figure}

\subsection{Evaluation Protocol}\label{sec:exp-eval}
Answers are selected based on the highest logit among candidate option letters at the answer position~\citep{hendrycks2021mmlu,robinson2023leveraging}, with softmax normalization used to compute correct-answer probabilities. We use accuracy to evaluate overall question-answering performance. For mechanistic analysis, we compare accuracy under full-input and audio knockout conditions and report accuracy drop and audio contribution gain (ACG), as defined in Section~\ref{sec:mech}. We further examine layer-wise recovery curves, audio attention, and direct-path intervention effects to characterize how audio information is processed across different stages. To evaluate BTA, we compare accuracy and ACG before and after adaptation to assess improvements in nonspeech audio utilization and overall task performance, while examining whether speech performance is preserved. All evaluations follow the same prompting, answer scoring, and audio knockout protocols.

\subsection{Implementation Details}\label{sec:impl}
All mechanistic analyses use frozen base models, with only probe parameters updated during probing \citep{alain2016probes}. Attention and readout interventions~\citep{wang2025mata,li2023iti} and layer-wise activation patching~\citep{geva2023dissecting,meng2022rome,zhang2024patching} follow consistent protocols across models. For activation patching, we select the first 40 eligible examples per audio type in dataset order, with at most 2,500 tokens and $m^{\mathrm{full}}-m^{\mathrm{knockout}}\geq 0.5$, and report median recovery curves. Attention interventions target the first quarter of language-model layers, while readout interventions target the answer position at candidate layers near one-half, five-eighths, and three-quarters of model depth. Intervention settings are selected using validation-set ACG. During BTA training, pretrained weights remain frozen, and only early- and late-layer LoRA parameters~\citep{hu2021lora} are jointly optimized using the objectives in Section~\ref{sec:bta-obj}.

%% file: 6_results.tex
\section{Results}\label{sec:result}

\subsection{Overall Performance and Audio Utilization}
\label{sec:overall}

BTA improves nonspeech task accuracy over the base models, with particularly strong gains on sound, as shown in Table~\ref{tab:main}. On MMAU-Pro, sound accuracy increases by 14.5, 21.4, and 16.5 percentage points for MOSS-4B, MOSS-8B, and Audio Flamingo 3. Improvements on music are generally smaller, and BTA does not consistently outperform conventional LoRA or MSG in accuracy. However, accuracy alone does not establish whether these improvements arise from greater reliance on audio evidence.

\begin{figure}[t]
    \centering
    \includegraphics[
        width=1\linewidth,
        trim={0pt 0pt 0pt 0pt},
        clip
    ]{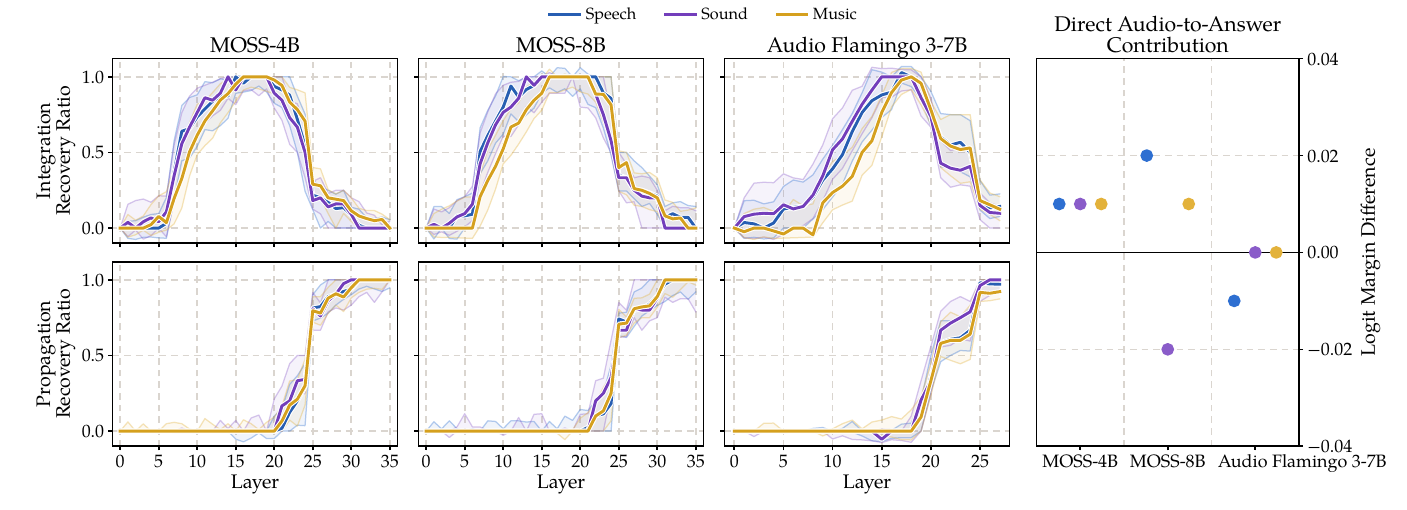}
    \vspace{-7mm}
    \caption{\textbf{Audio information flow through text representations in LALMs.}
    The top and bottom rows show layer-wise recovery ratios for Audio-to-Text Integration and Text-to-Answer Propagation, respectively, across three LALMs on MMAU-Pro. The rightmost panel shows the logit-margin difference between full-input predictions and predictions with direct audio-to-answer attention blocked.}
    \label{fig:recovery}
\end{figure}

BTA yields more consistent improvements in nonspeech audio utilization than competing adaptation methods, as illustrated in Figure~\ref{fig:acg}. Across three models and three benchmarks, ACG increases in all 18 nonspeech settings relative to the base models, as detailed in Table~\ref{tab:acg-significance}. Although not every increase is statistically significant, sound gains on MMAU-Pro are significant for all three models under paired Wilcoxon signed-rank tests. Notably, BTA outperforms both LoRA and MSG in ACG across all nine sound settings. For example, on MMAU-Pro sound tasks with MOSS-4B, LoRA achieves 66.0\% accuracy but reduces ACG by 1.6 percentage points, whereas BTA achieves comparable accuracy of 65.0\% while increasing ACG by 2.8 points. This contrast indicates that accuracy gains do not necessarily reflect increased audio utilization. Table~\ref{tab:audio-dependence} compares full-input and audio-knockout accuracy gains on MMAU-Pro sound tasks. BTA's gains shrink under knockout across all three models, whereas LoRA and MSG retain large gains without audio.

\begin{table*}[t]
\centering
\small
\begin{tabular*}{\textwidth}{@{\extracolsep{\fill}}llccc@{}}
\toprule
Benchmark & Model & Speech & Sound & Music \\
\midrule
\multirow{3}{*}{MMAU-Pro}
& MOSS-4B & $+0.4$ ($0.86$) & $+2.8$ ($0.001$) & $+2.9$ ($0.06$) \\
& MOSS-8B & $-0.8$ ($0.52$) & $+5.1$ ($<0.001$) & $+1.4$ ($0.38$) \\
& Audio Flamingo 3 & $+0.4$ ($0.36$) & $+7.9$ ($<0.001$) & $+3.5$ ($0.18$) \\
\midrule
\multirow{3}{*}{MMAR}
& MOSS-4B & $+0.6$ ($0.71$) & $+6.0$ ($0.04$) & $+4.6$ ($0.08$) \\
& MOSS-8B & $+1.2$ ($0.57$) & $+7.5$ ($0.02$) & $+1.1$ ($0.93$) \\
& Audio Flamingo 3 & $-0.1$ ($0.44$) & $+2.3$ ($0.20$) & $+1.7$ ($0.35$) \\
\midrule
\multirow{3}{*}{AIR-Bench}
& MOSS-4B & $+0.2$ ($0.69$) & $+1.1$ ($0.04$) & $+1.4$ ($0.19$) \\
& MOSS-8B & $-0.1$ ($0.54$) & $+4.2$ ($0.01$) & $+4.5$ ($0.01$) \\
& Audio Flamingo 3 & $+0.4$ ($0.03$) & $+5.1$ ($<0.001$) & $+3.9$ ($0.001$) \\
\bottomrule
\end{tabular*}
\caption{Changes in audio contribution gain ($\Delta$ACG, percentage points) relative to the base models. Parentheses report paired Wilcoxon signed-rank test $p$-values computed from per-example ACG changes. AIR-Bench results use MMAU-Pro-adapted models.}
\label{tab:acg-significance}
\end{table*}

\begin{table}[t]
\centering
\small
\setlength{\tabcolsep}{3pt}
\begin{tabular*}{\linewidth}{@{\extracolsep{\fill}}lccc@{}}
\toprule
Method & MOSS-4B & MOSS-8B & Audio Flamingo 3 \\
\midrule
LoRA & $+15.5 / +22.3$ & $+24.3 / +23.3$ & $+15.0 / +14.1$ \\
MSG & $+15.0 / +22.3$ & $+24.3 / +23.8$ & $+17.5 / +14.1$ \\
BTA & $+14.5 / +7.8$ & $+21.4 / +9.7$ & $+16.5 / +4.9$ \\
\bottomrule
\end{tabular*}
\caption{Accuracy improvements on MMAU-Pro sound tasks under full-input and audio knockout conditions. Each entry reports $\Delta$Accuracy under full audio / audio knockout (percentage points) relative to the corresponding base model.}
\label{tab:audio-dependence}
\end{table}

These improvements are achieved with substantially fewer trainable parameters while largely preserving speech performance. As reported in Table~\ref{tab:main}, speech accuracy changes by at most 1.7 percentage points relative to the base models, while BTA uses only 43--55\% of the trainable parameters required by LoRA and MSG. On AIR-Bench, BTA also improves sound and music accuracy across all three models, although the gains are modest. These findings motivate further investigation into where the underlying speech--nonspeech utilization gap emerges.

\subsection{Audio Information Is Decodable but Underutilized}
\label{sec:encoding}

Nonspeech audio information remains readily decodable after audio encoding, despite its limited contribution to final predictions. As shown in Figure~\ref{fig:probing}(a), linear probes on encoder and adapter representations substantially outperform random-feature baselines across all three LALMs. For example, MOSS-4B achieves 85.0\% and 85.5\% probe accuracy for sound at the encoder and adapter outputs, respectively, compared with 14.2\% using random features. Probe accuracy differs by at most 1.3 percentage points between encoder and adapter outputs, suggesting limited loss of decodable information during modality adaptation. However, Figure~\ref{fig:probing}(b) shows that sound and music exhibit lower average ACG than speech across all three models, despite their highly decodable representations. These findings suggest that audio encoding alone cannot explain the speech--nonspeech gap, motivating further analysis of audio information processing within the language model.

\begin{figure}[t]
    \centering
    \includegraphics[
        width=0.95\linewidth,
        trim={0pt 0pt 0pt 0pt},
        clip
    ]{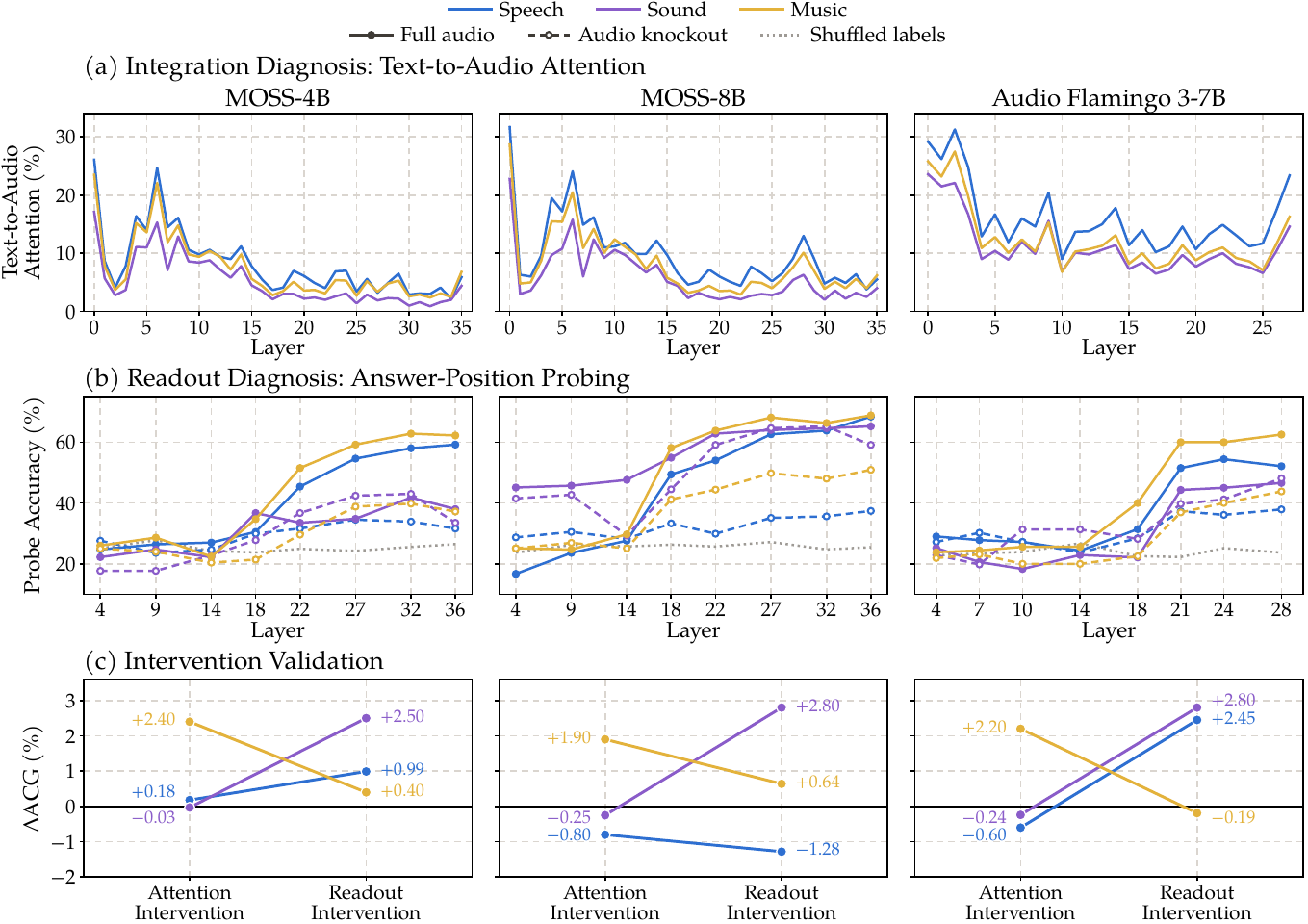}
    \caption{\textbf{Diagnosis and validation of nonspeech audio bottlenecks across three LALMs on MMAU-Pro.}
    (a) Layer-wise text-to-audio attention across speech, sound, and music.
    (b) Answer-position probing accuracy under full-audio and audio knockout conditions, with shuffled labels as a baseline.
    (c) $\Delta\mathrm{ACG}$ under early-layer attention and answer-position readout interventions.}
    \label{fig:bottleneck_validation}
\end{figure}

\subsection{Locating the Speech--Nonspeech Gap in Information Flow}
\label{sec:flow-results}

Direct audio-to-answer attention has a limited effect on final predictions. As shown in the rightmost panel of Figure~\ref{fig:recovery}, blocking attention from the answer position to audio tokens produces absolute mean logit-margin differences no greater than 0.02 across all three LALMs. Table~\ref{tab:direct-path} shows that complete audio knockout produces substantially larger logit-margin changes than direct-path blocking. This contrast motivates examining audio influence through intermediate text representations.

\begin{table*}[t]
\centering
\small
\renewcommand{\arraystretch}{1.15}
\begin{tabularx}{\textwidth}{l|lYYY}
\toprule
\textbf{Intervention} & \textbf{Model} & \textbf{Speech} & \textbf{Sound} & \textbf{Music} \\
\midrule
\multirow{3}{*}{Complete audio knockout} & MOSS-4B          & 1.65 & 0.92 & 1.58 \\
                                         & MOSS-8B          & 1.55 & 0.88 & 1.41 \\
                                         & Audio Flamingo 3 & 0.98 & 0.74 & 1.17 \\
\midrule
\multirow{3}{*}{Direct-path blocking}    & MOSS-4B          & 0.014    & 0.007    & 0.006    \\
                                         & MOSS-8B          & 0.015    & $-0.016$ & 0.008    \\
                                         & Audio Flamingo 3 & $-0.010$ & 0.001    & $-0.004$ \\
\bottomrule
\end{tabularx}
\caption{Mean correct-answer logit-margin changes under complete audio knockout and answer-position-only blocking on MMAU-Pro. Positive values indicate reductions relative to the full-input condition. Knockout and direct-path values use different precisions to preserve small effects.}
\label{tab:direct-path}
\end{table*}

Layer-wise activation patching reveals that audio-type differences emerge during audio-to-text integration rather than text-to-answer propagation. The integration recovery curves in the top row of Figure~\ref{fig:recovery} show that music exhibits weaker or delayed recovery compared with speech, while sound follows a more similar pattern. In contrast, the propagation recovery curves in the bottom row exhibit comparable rising patterns across all three audio types. Notably, the decline in integration recovery at later layers coincides with increasing propagation recovery, consistent with audio-dependent effects being transferred from intermediate text representations to the answer position. These findings indicate that integration, rather than propagation, is a major source of audio-type differences, motivating further analysis of the distinct bottlenecks in sound and music.

\subsection{Distinct Bottlenecks in Sound and Music}
\label{sec:bottleneck-results}

\begin{table*}[t]
\centering
\caption{\textbf{Ablation study of Bottleneck-Targeted Adaptation (BTA) on MMAU-Pro and MMAR using MOSS-Audio-4B-Instruct.}
Accuracy (Acc., \%) and audio contribution gain (ACG, \%) are reported for speech (Spe.), sound (Snd.), and music (Mus.). Ablations examine the effects of adaptation stages, individual training objectives, and speech preservation. Avg denotes the unweighted mean across the six benchmark--audio-type settings for each metric. The best results in each column are shown in bold.}
\label{tab:ablation}
\fontsize{8pt}{7.5pt}\selectfont
\setlength{\tabcolsep}{3pt}
\renewcommand{\arraystretch}{1.15}
\begin{tabularx}{1\textwidth}{l|YYYYYY|YYYYYY|YY}
\toprule
\multirow{3}{*}{\textbf{Configuration}} & \multicolumn{6}{c|}{\textbf{MMAU-Pro (ID)}} & \multicolumn{6}{c|}{\textbf{MMAR (ID)}} & \multicolumn{2}{c}{\multirow{2}{*}{\textbf{Avg}}} \\
\cmidrule(lr){2-7}\cmidrule(lr){8-13}
 & \multicolumn{3}{c}{Acc.} & \multicolumn{3}{c|}{ACG} & \multicolumn{3}{c}{Acc.} & \multicolumn{3}{c|}{ACG} & & \\
\cmidrule(lr){2-4}\cmidrule(lr){5-7}\cmidrule(lr){8-10}\cmidrule(lr){11-13}\cmidrule(lr){14-15}
 & Spe. & Snd. & Mus. & Spe. & Snd. & Mus. & Spe. & Snd. & Mus. & Spe. & Snd. & Mus. & Acc. & ACG \\
\midrule
Base model~\citep{yang2026mossaudio} & 57.5 & 50.5 & 68.0 & 22.5 & 1.8 & 15.4 & 72.9 & 48.5 & 41.5 & 23.3 & 13.6 & 0.2 & 56.5 & 12.8 \\
\textbf{BTA (Full)} & 56.4 & 65.0 & 69.4 & 22.9 & 4.6 & \textbf{18.3} & 74.6 & 54.5 & 43.9 & \textbf{23.9} & \textbf{19.6} & \textbf{4.8} & 60.6 & \textbf{15.7} \\
\specialrule{\lightrulewidth}{\belowrulesep}{0pt}
\rowcolor{bandA} \multicolumn{15}{c}{\rule[-0.9ex]{0pt}{3ex}\textit{Stage ablation}} \\
\specialrule{\lightrulewidth}{0pt}{\belowrulesep}
Early-only & 59.2 & 61.2 & 70.8 & \textbf{23.4} & 4.8 & 15.6 & 72.9 & 54.5 & \textbf{46.3} & 21.4 & 14.1 & $-$0.5 & 60.8 & 13.1 \\
Late-only & 57.5 & 61.7 & 69.7 & 21.7 & 3.3 & 15.3 & 74.6 & 51.5 & 39.0 & 21.3 & 13.4 & 0.3 & 59.0 & 12.5 \\
\specialrule{\lightrulewidth}{\belowrulesep}{0pt}
\rowcolor{bandB} \multicolumn{15}{c}{\rule[-0.9ex]{0pt}{3ex}\textit{Loss ablation}} \\
\specialrule{\lightrulewidth}{0pt}{\belowrulesep}
w/o Readout Loss~\citep{li2023contrastive} & 58.7 & 61.7 & 71.5 & 22.3 & 2.1 & 15.7 & \textbf{76.3} & 54.5 & 41.5 & 20.6 & 10.5 & $-$1.4 & 60.7 & 11.6 \\
w/o Prior Loss~\citep{li2018lwf} & 59.8 & 60.7 & 72.2 & 22.2 & 3.1 & 15.8 & 69.5 & 51.5 & 41.5 & 20.0 & 13.9 & 1.6 & 59.2 & 12.7 \\
w/o Integration Loss & 58.7 & \textbf{66.0} & \textbf{72.9} & 22.1 & \textbf{6.8} & 13.9 & 74.6 & 54.5 & 39.0 & 23.2 & 13.4 & $-$0.3 & \textbf{61.0} & 13.2 \\
w/o Grounding Loss & \textbf{60.3} & 59.2 & 71.1 & 21.2 & 3.8 & 15.9 & 71.2 & \textbf{57.6} & 41.5 & 20.4 & 13.8 & $-$1.3 & 60.2 & 12.3 \\
\specialrule{\lightrulewidth}{\belowrulesep}{0pt}
\rowcolor{bandC} \multicolumn{15}{c}{\rule[-0.9ex]{0pt}{3ex}\textit{Preservation ablation}} \\
\specialrule{\lightrulewidth}{0pt}{\belowrulesep}
w/o Speech Preservation & 57.0 & 62.6 & 69.0 & 19.4 & 4.2 & 16.1 & 72.9 & 51.5 & 39.0 & 20.2 & 13.4 & $-$0.1 & 58.7 & 12.2 \\
\bottomrule
\end{tabularx}
\end{table*}

Sound and music exhibit distinct bottlenecks in audio utilization. As shown in Figure~\ref{fig:bottleneck_validation}(a), sound often receives less text-to-audio attention than music. However, music exhibits weaker and delayed integration recovery in Figure~\ref{fig:recovery}, indicating that attention magnitude alone cannot explain integration effectiveness. This pattern suggests an integration bottleneck for music. By contrast, sound exhibits speech-like integration and propagation recovery. Yet its answer-position probes show little change under audio knockout, despite exceeding the shuffled-label baseline in Figure~\ref{fig:bottleneck_validation}(b). Together, these findings suggest that audio-dependent sound effects have limited influence on final predictions, consistent with a readout bottleneck.

Targeted interventions provide further evidence for these distinct bottlenecks. As shown in Figure~\ref{fig:bottleneck_validation}, enhancing early-layer audio attention increases music ACG by 2.40, 1.90, and 2.20 percentage points across MOSS-4B, MOSS-8B, and Audio Flamingo 3 on MMAU-Pro, while producing negligible changes for sound. Conversely, readout intervention increases sound ACG by 2.50, 2.80, and 2.80 percentage points, with smaller or inconsistent effects on music. These contrasting responses support an integration bottleneck in music and a readout bottleneck in sound. These findings motivate BTA, which improves nonspeech audio utilization as demonstrated in Section~\ref{sec:overall}. We next examine the contributions of its targeted adaptation stages and training objectives through ablation studies.

\subsection{Ablation Studies}
\label{sec:ablation}

Joint adaptation of early and late layers yields stronger overall audio utilization than adapting either stage alone, as shown in Table~\ref{tab:ablation}. Full BTA achieves an average ACG of 15.7\%, compared with 13.1\% and 12.5\% for early-only and late-only adaptation, respectively. On MMAR, music ACG reaches 4.8\% with Full BTA but falls to -0.5\% and 0.3\% under the two single-stage configurations. Sound exhibits a similar advantage from joint adaptation on MMAR, although early-only yields marginally higher sound ACG on MMAU-Pro. These results suggest that adapting both stages provides more consistent improvements in nonspeech audio utilization.

The diagnosis-guided objectives contribute differently to sound and music utilization. Removing the integration loss reduces music ACG from 18.3\% to 13.9\% on MMAU-Pro and from 4.8\% to $-$0.3\% on MMAR. In contrast, removing the readout loss reduces sound ACG from 4.6\% to 2.1\% and from 19.6\% to 10.5\%, respectively. Removing the grounding or prior preservation loss also reduces average ACG, indicating their complementary roles in audio utilization. Furthermore, without speech preservation, speech ACG decreases from 22.9\% to 19.4\% on MMAU-Pro and from 23.9\% to 20.2\% on MMAR. Together, these results support the complementary roles of targeted parameter adaptation and diagnosis-guided training objectives in BTA. To isolate the contribution of diagnosis-guided objectives, Table~\ref{tab:ce-only} compares BTA with cross-entropy-only (CE-Only) training using the same early- and late-layer LoRA architecture. BTA yields larger ACG gains for sound and music while better preserving speech audio contribution, although CE-Only achieves higher music accuracy.

\begin{table}[t]
\centering
\small
\setlength{\tabcolsep}{4pt}
\begin{tabular*}{\linewidth}{@{\extracolsep{\fill}}lccc@{}}
\toprule
Configuration & Speech & Sound & Music \\
\midrule
CE-Only & $+1.8 / -2.3$ & $+10.6 / +1.3$ & $+3.7 / +0.6$ \\
BTA (Full) & $-1.1 / +0.4$ & $+14.5 / +2.8$ & $+1.4 / +2.9$ \\
\bottomrule
\end{tabular*}
\caption{Comparison of CE-Only training and Full BTA on MMAU-Pro using MOSS-Audio-4B-Instruct. Each entry reports $\Delta$Accuracy / $\Delta$ACG (percentage points) relative to the base model. Both methods use the same early- and late-layer LoRA architecture.}
\label{tab:ce-only}
\end{table}

%% file: 7_conclusion.tex
\section{Conclusion}\label{sec:conclusion}
In this work, we investigated the speech--nonspeech utilization gap in large audio-language models through representation probing, causal information-flow analysis, and targeted interventions. Across three LALMs, we found that nonspeech information remains decodable after audio encoding, while utilization differences arise primarily during language-model processing. Further analysis revealed distinct processing limitations: weaker and delayed audio-to-text integration for music and limited audio-dependent influence at answer readout for sound. Guided by these findings, we proposed bottleneck-targeted adaptation (BTA), combining early- and late-layer LoRA with diagnosis-guided training objectives. Experiments showed improved nonspeech audio utilization, particularly for sound, while largely preserving speech performance with substantially fewer trainable parameters. Evaluation on AIR-Bench further showed modest cross-benchmark generalization. Future work will extend this analysis to multi-source audio and joint audio-video reasoning tasks.

%% file: ref.bib
@inproceedings{tang2024salmonn,
  title     = {{SALMONN}: Towards Generic Hearing Abilities for Large Language Models},
  author    = {Changli Tang and Wenyi Yu and Guangzhi Sun and Xianzhao Chen and Tian Tan and Wei Li and Lu Lu and Zejun Ma and Chao Zhang},
  booktitle = {International Conference on Learning Representations (ICLR)},
  year      = {2024}
}

@article{chu2024qwen2audio,
  title     = {{Qwen2-Audio} Technical Report},
  author    = {Yunfei Chu and Jin Xu and Qian Yang and Haojie Wei and Xipin Wei and Zhifang Guo and Yichong Leng and Yuanjun Lv and Jinzheng He and Junyang Lin and Chang Zhou and Jingren Zhou},
  journal   = {arXiv preprint arXiv:2407.10759},
  year      = {2024}
}

@inproceedings{goel2025audioflamingo3,
  title     = {{Audio Flamingo 3}: Advancing Audio Intelligence with Fully Open Large Audio Language Models},
  author    = {Sreyan Ghosh and Arushi Goel and Jaehyeon Kim and Sonal Kumar and Zhifeng Kong and Lee, Sang-gil and Chao-Han Huck Yang and Ramani Duraiswami and Dinesh Manocha and Rafael Valle and Bryan Catanzaro},
  booktitle = {Advances in Neural Information Processing Systems (NeurIPS)},
  year      = {2025}
}

@article{yang2026mossaudio,
  title     = {{MOSS-Audio} Technical Report},
  author={Chen Yang and Chufan Yu and Hanfu Chen and Jie Zhu and Jingqi Chen and Ke Chen and Wenxuan Wang and Yang Wang and Yaozhou Jiang and Yi Jiang and Zhengyuan Lin and Ziqi Chen and Zhaoye Fei and Chenghao Liu and Donghua Yu and Jun Zhan and Kang Yu and Kexin Huang and Liwei Fan and Mingshu Chen and Qinyuan Cheng and Ruixiao Li and Shimin Li and Songlin Wang and Xingjian Zhao and Yang Gao and Yitian Gong and Yiyang Zhang and Zhe Xu and Xipeng Qiu},
  journal   = {arXiv preprint arXiv:2606.01802},
  year      = {2026}
}

@inproceedings{gong2024ltu,
  title     = {Listen, Think, and Understand},
  author    = {Yuan Gong and Hongyin Luo and Alexander H. Liu and Leonid Karlinsky and James Glass},
  booktitle = {International Conference on Learning Representations (ICLR)},
  year      = {2024}
}

@article{kimiteam2025kimiaudio,
  title     = {{Kimi-Audio} Technical Report},
  author    = {{KimiTeam} and Ding Ding and Zeqian Ju and Yichong Leng and Songxiang Liu and Tong Liu and Zeyu Shang and Kai Shen and Wei Song and Xu Tan and Heyi Tang and Zhengtao Wang and Chu Wei and Yifei Xin and Xinran Xu and Jianwei Yu and Yutao Zhang and Xinyu Zhou and Y. Charles and Jun Chen and Yanru Chen and Yulun Du and Weiran He and Zhenxing Hu and Guokun Lai and Qingcheng Li and Yangyang Liu and Weidong Sun and Jianzhou Wang and Yuzhi Wang and Yuefeng Wu and Yuxin Wu and Dongchao Yang and Hao Yang and Ying Yang and Zhilin Yang and Aoxiong Yin and Ruibin Yuan and Yutong Zhang and Zaida Zhou},
  journal   = {arXiv preprint arXiv:2504.18425},
  year      = {2025}
}

@inproceedings{sakshi2025mmau,
  title     = {{MMAU}: A Massive Multi-Task Audio Understanding and Reasoning Benchmark},
  author    = {S Sakshi and Utkarsh Tyagi and Sonal Kumar and Ashish Seth and Ramaneswaran Selvakumar and Oriol Nieto and Ramani Duraiswami and Sreyan Ghosh and Dinesh Manocha},
  booktitle = {International Conference on Learning Representations (ICLR)},
  year      = {2025}
}

@inproceedings{kumar2026mmaupro,
  title     = {{MMAU-Pro}: A Challenging and Comprehensive Benchmark for Holistic Evaluation of Audio General Intelligence},
  author    = {Sonal Kumar and Šimon Sedláček and Vaibhavi Lokegaonkar and Fernando López and Wenyi Yu and Nishit Anand and Hyeonggon Ryu and Lichang Chen and Maxim Plička and Miroslav Hlaváček and William Fineas Ellingwood and Sathvik Udupa and Siyuan Hou and Allison Ferner and Sara Barahona and Cecilia Bolaños and Satish Rahi and Laura Herrera-Alarcón and Satvik Dixit and Siddhi Patil and Soham Deshmukh and Lasha Koroshinadze and Yao Liu and Leibny Paola Garcia Perera and Eleni Zanou and Themos Stafylakis and Joon Son Chung and David Harwath and Chao Zhang and Dinesh Manocha and Alicia Lozano-Diez and Santosh Kesiraju and Sreyan Ghosh and Ramani Duraiswami},
  booktitle = {AAAI Conference on Artificial Intelligence (AAAI)},
  pages     = {22688--22697},
  year      = {2026}
}

@inproceedings{ma2025mmar,
  title     = {{MMAR}: A Challenging Benchmark for Deep Reasoning in Speech, Audio, Music, and Their Mix},
  author    = {Ziyang Ma and Yinghao Ma and Yanqiao Zhu and Chen Yang and Yi-Wen Chao and Ruiyang Xu and Wenxi Chen and Yuanzhe Chen and Zhuo Chen and Jian Cong and Kai Li and Keliang Li and Siyou Li and Xinfeng Li and Xiquan Li and Zheng Lian and Yuzhe Liang and Minghao Liu and Zhikang Niu and Tianrui Wang and Yuping Wang and Yuxuan Wang and Yihao Wu and Guanrou Yang and Jianwei Yu and Ruibin Yuan and Zhisheng Zheng and Ziya Zhou and Haina Zhu and Wei Xue and Emmanouil Benetos and Kai Yu and Eng-Siong Chng and Xie Chen},
  booktitle = {Advances in Neural Information Processing Systems (NeurIPS)},
  year      = {2025}
}

@inproceedings{weck2024muchomusic,
  title     = {{MuChoMusic}: Evaluating Music Understanding in Multimodal Audio-Language Models},
  author    = {Benno Weck and Ilaria Manco and Emmanouil Benetos and Elio Quinton and George Fazekas and Dmitry Bogdanov},
  booktitle = {International Society for Music Information Retrieval Conference (ISMIR)},
  year      = {2024}
}

@inproceedings{yin2026sseu,
  title     = {Can Large Audio Language Models Understand Audio Well? {Speech}, Scene and Events Understanding Benchmark for {LALMs}},
  author    = {Han Yin and Jung-Woo Choi},
  booktitle = {IEEE International Conference on Acoustics, Speech and Signal Processing (ICASSP)},
  year      = {2026}
}

@inproceedings{yang2024airbench,
  title     = {{AIR-Bench}: Benchmarking Large Audio-Language Models via Generative Comprehension},
  author    = {Qian Yang and Jin Xu and Wenrui Liu and Yunfei Chu and Ziyue Jiang and Xiaohuan Zhou and Yichong Leng and Yuanjun Lv and Zhou Zhao and Chang Zhou and Jingren Zhou},
  booktitle = {Annual Meeting of the Association for Computational Linguistics (ACL)},
  pages     = {1979--1998},
  year      = {2024}
}

@inproceedings{hendrycks2021mmlu,
  title     = {Measuring Massive Multitask Language Understanding},
  author    = {Dan Hendrycks and Collin Burns and Steven Basart and Andy Zou and Mantas Mazeika and Dawn Song and Jacob Steinhardt},
  booktitle = {International Conference on Learning Representations (ICLR)},
  year      = {2021}
}

@inproceedings{robinson2023leveraging,
  title     = {Leveraging Large Language Models for Multiple Choice Question Answering},
  author    = {Joshua Robinson and David Wingate},
  booktitle = {International Conference on Learning Representations (ICLR)},
  year      = {2023}
}

@article{foo2026glitters,
  title     = {All That Glitters Is Not Audio: Rethinking Text Priors and Audio Reliance in Audio-Language Evaluation},
  author    = {Leonardo Haw-Yang Foo and Chih-Kai Yang and Chen-An Li and Ke-Han Lu and Lee, Hung-yi},
  journal   = {arXiv preprint arXiv:2604.24401},
  year      = {2026}
}

@inproceedings{wang2025audiotextdisagree,
  title     = {When Audio and Text Disagree: Revealing Text Bias in Large Audio-Language Models},
  author    = {Cheng Wang and Gelei Deng and Xianglin Yang and Han Qiu and Tianwei Zhang},
  booktitle = {Conference on Empirical Methods in Natural Language Processing (EMNLP)},
  pages     = {4878--4888},
  year      = {2025}
}

@inproceedings{pang2026voxparadox,
  title     = {Do Audio {LLMs} Listen or Read? {Analyzing} and Mitigating Paralinguistic Failures with {VoxParadox}},
  author    = {Jiacheng Pang and Ashutosh Chaubey and Mohammad Soleymani},
  booktitle = {International Conference on Machine Learning (ICML)},
  year      = {2026}
}

@article{sun2026sonicbench,
  title     = {{SonicBench}: Dissecting the Physical Perception Bottleneck in Large Audio Language Models},
  author    = {Yirong Sun and Yanjun Chen and Xin Qiu and Gang Zhang and Hongyu Chen and Daokuan Wu and Chengming Li and Min Yang and Dawei Zhu and Wei Zhang and Xiaoyu Shen},
  journal   = {arXiv preprint arXiv:2601.11039},
  year      = {2026}
}

@inproceedings{kulkarni26_interspeech,
  title     = {A Closer Look at Failure Modes in Temporal Understanding of Large Audio-Language Models},
  author    = {Apoorva Kulkarni and Kaousheik Jayakumar and Sreyan Ghosh and Sarah Wiegreffe and Dinesh Manocha and Ramani Duraiswami},
  booktitle = {Annual Conference of the International Speech Communication Association (Interspeech)},
  pages     = {893--897},
  year      = {2026}
}

@inproceedings{chen2025listen,
  title     = {Do Audio {LLMs} Really {LISTEN}, or Just Transcribe? {Measuring} Lexical vs. Acoustic Emotion Cues Reliance},
  author    = {Jingyi Chen and Zhimeng Guo and Jiyun Chun and Pichao Wang and Andrew Perrault and Micha Elsner},
  booktitle = {Conference of the European Chapter of the Association for Computational Linguistics (EACL)},
  pages     = {5848--5877},
  year      = {2026}
}

@inproceedings{kuan2025truehear,
  title     = {Can Large Audio-Language Models Truly Hear? {Tackling} Hallucinations with Multi-Task Assessment and Stepwise Audio Reasoning},
  author    = {Kuan, Chun-Yi and Lee, Hung-yi},
  booktitle = {IEEE International Conference on Acoustics, Speech and Signal Processing (ICASSP)},
  pages     = {1--5},
  year      = {2025}
}

@inproceedings{rouditchenko2025omnir1,
  title     = {{Omni-R1}: Do You Really Need Audio to Fine-Tune Your Audio {LLM}?},
  author    = {Andrew Rouditchenko and Saurabhchand Bhati and Edson Araujo and Samuel Thomas and Hilde Kuehne and Rogerio Feris and James Glass},
  booktitle = {IEEE Automatic Speech Recognition and Understanding Workshop (ASRU)},
  pages     = {1--7},
  year      = {2025}
}

@inproceedings{kuan2025listen,
  title     = {Teaching Audio-Aware Large Language Models What Does Not Hear: Mitigating Hallucinations through Synthesized Negative Samples},
  author    = {Kuan, Chun-Yi and Lee, Hung-yi},
  booktitle = {Annual Conference of the International Speech Communication Association (Interspeech)},
  pages     = {2073--2077},
  year      = {2025}
}

@inproceedings{yang2025audiolens,
  title     = {{AudioLens}: A Closer Look at Auditory Attribute Perception of Large Audio-Language Models},
  author    = {Chih-Kai Yang and Neo Ho and Yi-Jyun Lee and Lee, Hung-yi},
  booktitle = {IEEE Automatic Speech Recognition and Understanding Workshop (ASRU)},
  year      = {2025}
}

@inproceedings{chen2026causaltracing,
  title     = {Causal Tracing of Audio-Text Fusion in Large Audio Language Models},
  author    = {Wei-Chih Chen and Huang, Chien-yu and Lee, Hung-yi},
  booktitle = {Annual Conference of the International Speech Communication Association (Interspeech)},
  year      = {2026}
}

@article{zhang2026direct,
  title     = {Direct or Mediated? {Task-Dependent} Audio Information Routing in Large Audio Language Models},
  author    = {Yizhou Zhang and Wangjin Zhou and Xin Gu and Yichi Wang and Wei Tan and Yi Zhao and Zhi Gong and Keisuke Imoto and Tatsuya Kawahara},
  journal   = {arXiv preprint arXiv:2608.27026},
  year      = {2026}
}

@article{koduru2026heard,
  title     = {Heard but Not Heeded: Paralinguistic Information Encoding and Loss in Audio-Language Models},
  author    = {Bhuvan Koduru and Dareen Safar B Alharthi and Rita Singh and Bhiksha Raj},
  journal   = {arXiv preprint arXiv:2609.00727},
  year      = {2026}
}

@article{peng2026separating,
  title     = {Separating Decision-Rule Misalignment from Readout-Coverage Limitations in Speech Language Models},
  author    = {Linkai Peng and Baorian Nuchged},
  journal   = {arXiv preprint arXiv:2608.06409},
  year      = {2026}
}

@inproceedings{cho2026who,
  title     = {Who Wins the Conflict? {Mechanistic} Interpretability of Text Bias in Audio {LLMs}},
  author    = {Hyebin Cho and Suho Yoo and Jaehyuk Jang and Changick Kim and Joon Son Chung},
  booktitle = {Conference on Empirical Methods in Natural Language Processing (EMNLP)},
  year      = {2026}
}

@inproceedings{zhao2026emotionneurons,
  title     = {Discovering and Causally Validating Emotion-Sensitive Neurons in Large Audio-Language Models},
  author    = {Xiutian Zhao and Bj{\"o}rn Schuller and Berrak Sisman},
  booktitle = {Annual Meeting of the Association for Computational Linguistics (ACL)},
  pages     = {15056--15071},
  year      = {2026}
}

@inproceedings{suharitdamrong2026senses,
  title     = {From Senses to Decisions: The Information Flow of Auditory and Visual Perception in Multimodal {LLMs}},
  author    = {Wish Suharitdamrong and Muhammad Awais and Xiatian Zhu and Sara Atito},
  booktitle = {Advances in Neural Information Processing Systems (NeurIPS)},
  year      = {2026}
}

@inproceedings{zhang2025crossmodalflow,
  title     = {Cross-modal Information Flow in Multimodal Large Language Models},
  author    = {Zhi Zhang and Srishti Yadav and Fengze Han and Ekaterina Shutova},
  booktitle = {IEEE/CVF Conference on Computer Vision and Pattern Recognition (CVPR)},
  pages     = {19781--19791},
  year      = {2025}
}

@inproceedings{jo2026wheresound,
  title     = {Where Does the Sound Go? {Tracing} Acoustic Information Loss in Audio-Conditioned {LLMs}},
  author    = {Jo, Song-ha and Sehyun Lee and Soyoon Kim and Jaesik Choi and Sanghyuk Choi},
  booktitle = {Findings of the Association for Computational Linguistics (EMNLP Findings)},
  year      = {2026}
}

@inproceedings{meng2022rome,
  title     = {Locating and Editing Factual Associations in {GPT}},
  author    = {Kevin Meng and David Bau and Alex Andonian and Yonatan Belinkov},
  booktitle = {Advances in Neural Information Processing Systems (NeurIPS)},
  year      = {2022}
}

@inproceedings{alain2016probes,
  title     = {Understanding Intermediate Layers Using Linear Classifier Probes},
  author    = {Guillaume Alain and Yoshua Bengio},
  booktitle = {International Conference on Learning Representations (ICLR), Workshop Track},
  year      = {2017}
}

@inproceedings{geva2023dissecting,
  title     = {Dissecting Recall of Factual Associations in Auto-Regressive Language Models},
  author    = {Mor Geva and Jasmijn Bastings and Katja Filippova and Amir Globerson},
  booktitle = {Conference on Empirical Methods in Natural Language Processing (EMNLP)},
  year      = {2023}
}

@inproceedings{zhang2024patching,
  title     = {Towards Best Practices of Activation Patching in Language Models: Metrics and Methods},
  author    = {Fred Zhang and Neel Nanda},
  booktitle = {International Conference on Learning Representations (ICLR)},
  year      = {2024}
}

@inproceedings{vig2020causal,
  title     = {Investigating Gender Bias in Language Models Using Causal Mediation Analysis},
  author    = {Jesse Vig and Sebastian Gehrmann and Yonatan Belinkov and Sharon Qian and Daniel Nevo and Yaron Singer and Stuart Shieber},
  booktitle = {Advances in Neural Information Processing Systems (NeurIPS)},
  year      = {2020}
}

@article{heimersheim2024patching,
  title     = {How to Use and Interpret Activation Patching},
  author    = {Stefan Heimersheim and Neel Nanda},
  journal   = {arXiv preprint arXiv:2404.15255},
  year      = {2024}
}

@article{belinkov2022probing,
  title     = {Probing Classifiers: Promises, Shortcomings, and Advances},
  author    = {Yonatan Belinkov},
  journal   = {Computational Linguistics},
  volume    = {48},
  number    = {1},
  pages     = {207--219},
  year      = {2022}
}

@inproceedings{hewitt2019control,
  title     = {Designing and Interpreting Probes with Control Tasks},
  author    = {John Hewitt and Percy Liang},
  booktitle = {Conference on Empirical Methods in Natural Language Processing and International Joint Conference on Natural Language Processing (EMNLP-IJCNLP)},
  pages     = {2733--2743},
  year      = {2019}
}

@inproceedings{ravichander2021probing,
  title     = {Probing the Probing Paradigm: Does Probing Accuracy Entail Task Relevance?},
  author    = {Abhilasha Ravichander and Yonatan Belinkov and Eduard Hovy},
  booktitle = {Conference of the European Chapter of the Association for Computational Linguistics (EACL)},
  pages     = {3363--3377},
  year      = {2021}
}

@article{elazar2021amnesic,
  title     = {Amnesic Probing: Behavioral Explanation with Amnesic Counterfactuals},
  author    = {Yanai Elazar and Shauli Ravfogel and Alon Jacovi and Yoav Goldberg},
  journal   = {Transactions of the Association for Computational Linguistics},
  volume    = {9},
  pages     = {160--175},
  year      = {2021}
}

@inproceedings{geva2021ffn,
  title     = {Transformer Feed-Forward Layers Are Key-Value Memories},
  author    = {Mor Geva and Roei Schuster and Jonathan Berant and Omer Levy},
  booktitle = {Conference on Empirical Methods in Natural Language Processing (EMNLP)},
  pages     = {5484--5495},
  year      = {2021}
}

@inproceedings{geva2022ffn,
  title     = {Transformer Feed-Forward Layers Build Predictions by Promoting Concepts in the Vocabulary Space},
  author    = {Mor Geva and Avi Caciularu and Kevin Wang and Yoav Goldberg},
  booktitle = {Conference on Empirical Methods in Natural Language Processing (EMNLP)},
  pages     = {30--45},
  year      = {2022}
}

@article{turner2023actadd,
  title     = {Steering Language Models With Activation Engineering},
  author    = {Alexander Matt Turner and Lisa Thiergart and Gavin Leech and David Udell and Juan J. Vazquez and Ulisse Mini and Monte MacDiarmid},
  journal   = {arXiv preprint arXiv:2308.10248},
  year      = {2023}
}

@inproceedings{rimsky2024caa,
  title     = {Steering {Llama 2} via Contrastive Activation Addition},
  author    = {Nina Rimsky and Nick Gabrieli and Julian Schulz and Meg Tong and Evan Hubinger and Alexander Turner},
  booktitle = {Annual Meeting of the Association for Computational Linguistics (ACL)},
  pages     = {15504--15522},
  year      = {2024}
}

@inproceedings{li2023iti,
  title     = {Inference-Time Intervention: Eliciting Truthful Answers from a Language Model},
  author    = {Kenneth Li and Oam Patel and Fernanda Vi{\'e}gas and Hanspeter Pfister and Martin Wattenberg},
  booktitle = {Advances in Neural Information Processing Systems (NeurIPS)},
  year      = {2023}
}

@article{wang2025mata,
  title     = {Pay More Attention To Audio: Mitigating Imbalance of Cross-Modal Attention in Large Audio Language Models},
  author    = {Junyu Wang and Ziyang Ma and Zhengding Luo and Tianrui Wang and Meng Ge and Xiaobao Wang and Longbiao Wang},
  journal   = {arXiv preprint arXiv:2509.18816},
  year      = {2025}
}

@article{glazer2026audioheads,
  title     = {Are Audio-Language Models Listening? {Audio-Specialist} Heads for Adaptive Audio Steering},
  author    = {Neta Glazer and Lenny Aharon and Ethan Fetaya},
  journal   = {arXiv preprint arXiv:2603.06854},
  year      = {2026}
}

@inproceedings{hsu2025aad,
  title     = {Reducing Object Hallucination in Large Audio-Language Models via Audio-Aware Decoding},
  author    = {Hsu, Tzu-wen and Lu, Ke-Han and Chiang, Cheng-Han and Lee, Hung-yi},
  booktitle = {IEEE Automatic Speech Recognition and Understanding Workshop (ASRU)},
  pages     = {1--7},
  year      = {2025}
}

@inproceedings{chen2026caad,
  title     = {{CAAD}: Contrastive Audio-Aware Distillation for Efficient Speech Language Models},
  author    = {Chun-Wei Chen and Tzu-Quan Lin and Ke-Han Lu and Wei-Ping Huang and Lee, Hung-yi},
  booktitle = {Annual Conference of the International Speech Communication Association (Interspeech)},
  pages     = {6394--6399},
  doi       = {10.21437/Interspeech.2026-645},
  year      = {2026}
}

@article{huang2026iaan,
  title     = {Enhancing How Large Audio-Language Models Hear: Identifying and Amplifying Acoustic Neurons in the Audio Encoder},
  author    = {Yu-Han Huang and Chih-Kai Yang and Ke-Han Lu and An-Yu Cheng and Lee, Hung-yi},
  journal   = {arXiv preprint arXiv:2607.11801},
  year      = {2026}
}

@inproceedings{leng2024vcd,
  title     = {Mitigating Object Hallucinations in Large Vision-Language Models through Visual Contrastive Decoding},
  author    = {Sicong Leng and Hang Zhang and Guanzheng Chen and Xin Li and Shijian Lu and Chunyan Miao and Lidong Bing},
  booktitle = {IEEE/CVF Conference on Computer Vision and Pattern Recognition (CVPR)},
  year      = {2024}
}

@inproceedings{liu2024payingmoreattention,
  title     = {Paying More Attention to Image: A Training-Free Method for Alleviating Hallucination in {LVLMs}},
  author    = {Shi Liu and Kecheng Zheng and Wei Chen},
  booktitle = {European Conference on Computer Vision (ECCV)},
  year      = {2024}
}

@inproceedings{kang2025visualattentionsink,
  title     = {See What You Are Told: Visual Attention Sink in Large Multimodal Models},
  author    = {Seil Kang and Jinyeong Kim and Junhyeok Kim and Seong Jae Hwang},
  booktitle = {International Conference on Learning Representations (ICLR)},
  year      = {2025}
}

@inproceedings{hu2021lora,
  title     = {{LoRA}: Low-Rank Adaptation of Large Language Models},
  author    = {Edward J. Hu and Yelong Shen and Phillip Wallis and Zeyuan Allen-Zhu and Yuanzhi Li and Shean Wang and Lu Wang and Weizhu Chen},
  booktitle = {International Conference on Learning Representations (ICLR)},
  year      = {2022}
}

@inproceedings{li2026temporalcontrastive,
  title     = {Temporal Contrastive Decoding: A Training-Free Method for Large Audio-Language Models},
  author    = {Yanda Li and Yuhan Liu and Zirui Song and Yunchao Wei and Martin Tak{\'a}{\v{c}} and Salem Lahlou},
  booktitle = {Findings of the Association for Computational Linguistics (ACL Findings)},
  pages     = {14921--14934},
  year      = {2026}
}

@inproceedings{chen-etal-2026-aha,
  title     = {{AHA}: Aligning Large Audio-Language Models for Reasoning Hallucinations via Counterfactual Hard Negatives},
  author    = {Yanxi Chen and Wenhui Zhu and Xiwen Chen and Zhipeng Wang and Xin Li and Peijie Qiu and Hao Wang and Xuanzhao Dong and Yujian Xiong and Anderson Schneider and Yuriy Nevmyvaka and Yalin Wang},
  booktitle = {Findings of the Association for Computational Linguistics (ACL Findings)},
  pages     = {29294--29306},
  year      = {2026}
}

@inproceedings{ren-etal-2026-modality,
  title     = {Modality-Specific Gating for Large Audio-Language Models},
  author    = {Zhenni Ren and Juan Wang and Qiuchi Li and Lei Li and Chunxiao Gao and Huaping Zhang and Baohua Zhang},
  booktitle = {Conference on Empirical Methods in Natural Language Processing (EMNLP)},
  pages     = {34051--34065},
  year      = {2026}
}

@article{cosgrove2026mdpoaudio,
  title     = {Hallucination Reduction for {LLM}-Based Audio Understanding via Multimodal Direct Preference Optimization},
  author    = {Bebe Cosgrove and Aaron Isidore Grace and Weiran Wang},
  journal   = {arXiv preprint arXiv:2610.04004},
  year      = {2026}
}

@inproceedings{baid2026acpo,
  title     = {Don't Let the Video Speak: Audio-Contrastive Preference Optimization for Audio-Visual Language Models},
  author    = {Ami Baid and Zihui Xue and Kristen Grauman},
  booktitle = {European Conference on Computer Vision (ECCV)},
  year      = {2026}
}

@inproceedings{li2023contrastive,
  title     = {Contrastive Decoding: Open-ended Text Generation as Optimization},
  author    = {Xiang Lisa Li and Ari Holtzman and Daniel Fried and Percy Liang and Jason Eisner and Tatsunori Hashimoto and Luke Zettlemoyer and Mike Lewis},
  booktitle = {Annual Meeting of the Association for Computational Linguistics (ACL)},
  pages     = {12286--12312},
  year      = {2023}
}

@article{hinton2015distilling,
  title     = {Distilling the Knowledge in a Neural Network},
  author    = {Geoffrey Hinton and Oriol Vinyals and Jeff Dean},
  journal   = {arXiv preprint arXiv:1503.02531},
  year      = {2015}
}

@article{li2018lwf,
  title     = {Learning without Forgetting},
  author    = {Zhizhong Li and Derek Hoiem},
  journal   = {IEEE Transactions on Pattern Analysis and Machine Intelligence},
  volume    = {40},
  number    = {12},
  pages     = {2935--2947},
  year      = {2018}
}
